\documentclass[
 reprint,
 superscriptaddress,
 showkeys,
 nofootinbib,
 amsmath,amssymb,
 aps,
 pra,
]{revtex4-2}

\usepackage{soul}
\usepackage[justification = Justified, singlelinecheck = false]{caption}
\usepackage{subcaption}

\usepackage[normalem]{ulem}
\usepackage{bm}
\usepackage{amsfonts}
\usepackage{latexsym}
\usepackage[latin1]{inputenc}
\usepackage{tabularx}
\usepackage{array}
\usepackage{mathpazo}
\usepackage{mathtools}
\usepackage{graphicx} 
\usepackage{appendix}
\usepackage{booktabs}
\usepackage{dcolumn}
\usepackage[dvipsnames]{xcolor}
\usepackage{multirow}
\usepackage{acro}
\usepackage{hyperref}

\DeclareAcronym{GR}{short = GR, long = General Relativity}
\DeclareAcronym{EHT}{short = EHT, long = Event Horizon Telescope Collaboration}
\DeclareAcronym{ngEHT}{short = ngEHT, long = Next Generation Event Horizon Telescope Collaboration}
\DeclareAcronym{GRMHD}{short = GRMHD, long = general relativistic magneto-hydrodynamic}
\DeclareAcronym{ZAMO}{short = ZAMO, long = zero angular momentum observer}
\DeclareAcronym{EVPA}{short = EVPA, long = electric vector position angle}
\DeclareAcronym{ISCO}{short = ISCO, long = innermost stable circular orbit}
\DeclareAcronym{TCOs}{short = TCOs, long = timelike circular orbits}
\DeclareAcronym{LIGO}{short = LIGO, long = Laser Interferometer Gravitational-Wave Observatory}
\DeclareAcronym{SMBH}{short = SMBH, long = supermassive black hole}
\DeclareAcronym{EOS}{short = EoS, long = equation of state}
\DeclareAcronym{MHD}{short = MHD, long = magnetohydrodynamics}
\DeclareAcronym{BHAC}{short = BHAC, long = the Black Hole Accretion Code}
\DeclareAcronym{MKS}{short = MKS, long = modified Kerr-Schild}
\DeclareAcronym{CFL}{short = CFL, long = Courant-Friedrichs-Lewy}
\DeclareAcronym{GRRT}{short = GRRT, long = General Relativistic Ray Tracing}

\begin{document}

\title{Observational signatures of equilibrium thick accretion disks around Kerr black holes}
        
\author{Valentin O. Deliyski}
\email{valentin.deliyski@phys.uni-sofia.bg}
\affiliation{Department of Theoretical Physics, Faculty of Physics, Sofia University, Sofia 1164, Bulgaria}

\author{In\^{e}s Rainho}
\email{ines.andrade@uv.es}
\affiliation{Departamento de Astronom\'{i}a y Astrof\'{i}sica, Universitat de Val\`{e}ncia, Avinguda Vicent Andr\'{e}s Estell\'{e}s 19, 46100, Burjassot (Val\`{e}ncia), Spain}

\author{Galin N. Gyulchev}
\email{gyulchev@phys.uni-sofia.bg}
\affiliation{Department of Theoretical Physics, Faculty of Physics, Sofia University, Sofia 1164, Bulgaria}
\affiliation{Space Research and Technology Institute, Bulgarian Academy of Sciences, Acad. G. Bonchev Str., Bl. 1, 1113 Sofia, Bulgaria}

\author{Sergio Gimeno-Soler}
\email{sergio.gimeno@uv.es}
\affiliation{Departament de Did\`{a}ctica de la Matem\`{a}tica, Facultat de Formaci\'{o} del Professorat, Universitat de Val\`{e}ncia, Avda. dels Tarongers 4, 46022, Val\`{e}ncia, Spain}

\author{Jos\'{e} A. Font}
\email{j.antonio.font@uv.es}
\affiliation{Departamento de Astronom\'{i}a y Astrof\'{i}sica, Universitat de Val\`{e}ncia, Avinguda Vicent Andr\'{e}s Estell\'{e}s 19, 46100, Burjassot (Val\`{e}ncia), Spain}
\affiliation{Observatorio Astron\'{o}mico, Universitat de Val\`{e}ncia, C/ Catedr\'{a}tico Jos\'{e} Beltr\'{a}n 2, 46980, Paterna (Val\`{e}ncia), Spain}

\author{Stoytcho S. Yazadjiev}
\email{yazad@phys.uni-sofia.bg}
\affiliation{Department of Theoretical Physics, Faculty of Physics, Sofia University, Sofia 1164, Bulgaria}
\affiliation{Institute of Mathematics and Informatics, Bulgarian Academy of Sciences, Acad. G. Bonchev Str., Bl. 8, Sofia 1113, Bulgaria}
    
\begin{abstract}
We study the observational appearance of self-consistent equilibrium models of magnetized, thick accretion disks around Kerr black holes and demonstrate their applicability in modeling astrophysical sources, such as M87*. The models we consider incorporate a toroidal magnetic field directly into the hydrostatic balance of the disk and employ a physically motivated prescription for the specific angular momentum profile. We adapt these models to reproduce the observed 500 - 600 mJy radio flux from M87* and discuss how their parameters affect the polarized images seen by a distant observer. In particular, we show the impact of the angular momentum prescription on the polarization scrambling effects, occurring inside the disk, and how they can lead to a coherent generation of circular polarization. We further simulate a realistic observation of one of the models to demonstrate that they can reproduce the main features of the linearly polarized 2017 EHT observations. The main novelty of our approach is that it entirely bypasses the need for costly GRMHD time evolutions of simplistic initial data, namely constant specific angular momentum profile disks. This allows for a direct, controlled study of how the disk angular momentum profile and the resulting disk morphology and thermodynamics translate into observable quantities.
\end{abstract}

\maketitle

\section{\label{sec:intro}Introduction}
 
The direct imaging of a black hole at event-horizon scales
stands as one of the most remarkable achievements of modern
observational astrophysics.
When surrounded by a radiatively transparent plasma, a black
hole is expected to cast a characteristic dark shadow on the
observer's sky --- a region of strongly suppressed brightness
whose boundary is set by the photon capture cross-section of
the spacetime~\cite{Bardeen1973,Falcke2000} --- surrounded by
a bright ring of gravitationally lensed emission from the
near-horizon accretion flow.
%
In~2019, \ac{EHT} published the first
event-horizon-scale images of the supermassive black hole
M87$^*$, revealing an asymmetric bright emission ring of about
$42\,\mu\text{as}$ diameter encircling a
central brightness depression, in quantitative agreement with
the predictions of general relativity~(GR) for a
Kerr black hole~\cite{EHTCI,EHTCII,EHTCIII,EHTCIV,EHTCV,EventHorizonTelescope:2019ggy}.
Comparison of these images with an extensive library of
synthetic images produced from \ac{GRMHD} simulations of magnetized
accretion flows yielded a central mass for M87$^*$ of
$M = (6.5 \pm 0.7) \times 10^{9}\,M_{\odot}$~\cite{EHTCVI}.
%
Subsequent \ac{EHT} observations of M87$^*$ revealed a coherent
spiral pattern in linear polarization, indicative of ordered
magnetic fields threading the near-horizon emission
region~\cite{Akiyama_2021}, and have provided the first measurement of circular
polarization on event-horizon scales~\cite{Akiyama_2023},
reinforcing the preference for magnetically arrested
accretion flow~(MAD) models~\cite{Narayan2012,Yuan2014}.
The \ac{EHT} Collaboration has also imaged the Galactic center black
hole Sgr~A$^*$~\cite{EHTCSgrAI},
opening a second observational window on strong-field GR and
accretion physics around supermassive black holes.
 
These observations have established a new paradigm for
testing GR in the strong-field regime and constraining the
physical conditions of the accreting plasma on sub-parsec
scales.
The standard modelling strategy adopted by the \ac{EHT} Collaboration relies
on large libraries of synthetic images produced by coupling
\ac{GRMHD} simulations to polarized \ac{GRRT}
codes~\cite{EHTCV,EHTCVI,Raptor_II,Ipole,Aimar_2024}.
In the standard approach an accretion torus is initialized
from a hydrodynamical equilibrium solution --- most commonly a
constant specific angular momentum ``Polish doughnut''
\cite{Fishbone:1976,Abramowicz:1978,Kozlowski:1978,Font:2002} --- onto which a
weak, dynamically passive poloidal magnetic field is
superimposed as a perturbation.
The magneto-rotational instability~(MRI)~\cite{BalbusHawley1991}
then drives turbulence and angular momentum transport,
leading to infall of matter toward the black hole and the
eventual formation of a quasi-stationary, magnetically
dominated accretion flow.
These models have reproduced the key features of the \ac{EHT} observations and provide a solid baseline against which additional
physical ingredients can be systematically assessed. 

Two aspects of the initial setup are natural candidates for such refinement.
The first one is the consistency of the initial data.
The standard practice of dressing a purely hydrodynamical
equilibrium torus with an ad hoc poloidal magnetic field
produces initial data in which the fluid and electromagnetic
sectors are not in thermodynamic equilibrium with one another.
The self-consistent magnetized equilibrium solution of
Komissarov~\cite{Komissarov:2006nz},
which incorporates a purely toroidal magnetic field directly
into the hydrostatic balance of the torus, provides an
improvement in this regard.
However, dynamical evolutions of both types of initial data
have shown that highly magnetized tori built without
self-consistent magnetic initial data can be prone to
disruption, being accreted or expelled on dynamical
timescales rather than reaching a long-lived quasi-stationary
state~\cite{CruzOsorio2020}.
A further limitation is the simplicity of the angular
momentum distribution commonly assumed.
The constant specific angular momentum profile is a highly
idealized description of the accreting plasma, not expected to be
physically representative of realistic accretion flows around
supermassive black holes.
More flexible models incorporating non-constant angular
momentum distributions have been
developed~\cite{Qian2009,DaigneFont2004,GimenoFont:2017,Gimeno-Soler:2021ifv},
but their observational signatures have so far received
comparatively little attention.
 
A step toward more physically realistic
equilibrium models for thick magnetized accretion tori
around Kerr black holes was made by Gimeno-Soler et al. \cite{Gimeno-Soler:2021ifv}.
Building on the hydrodynamical variable angular momentum
framework of~\cite{Qian2009} and the magnetized equilibrium
construction of Komissarov~\cite{Komissarov:2006nz}, Ref.~\cite{Gimeno-Soler:2021ifv}
introduced a two-parameter prescription for the equatorial
distribution of the specific angular momentum
%
%
which allows to build models encompassing from the constant angular momentum limit to profiles arbitrarily close to the Keplerian distribution. The angular momentum distribution off the equatorial plane is then obtained via the construction of von~Zeipel cylinders.
The resulting solutions are stationary, axisymmetric,
self-consistent magnetized tori whose morphology and
thermodynamical properties depend on the angular momentum
distribution, the magnetization parameter at the disk center,
and the black hole spin.
These models are substantially more general than those
based on the standard constant angular momentum prescription (e.g.~\cite{Komissarov:2006nz})
and open the door to a systematic exploration of how the
angular momentum profile of the accreting plasma translates
into observable signatures.
 
In this paper we exploit the framework of~\cite{Gimeno-Soler:2021ifv} to study the
observational signatures of equilibrium thick magnetized
accretion tori around Kerr black holes, and directly compare
synthetic polarized images with the \ac{EHT} observations of
M87$^*$.
We explore five representative models, 
spanning a range of angular momentum profiles and disk
vertical extents, all with black hole spin~$a = 0.9$ and a
weakly magnetized central plasma~($\beta_{m,c} = 10$).
%
Synthetic polarized images are produced using our own
\ac{GRRT} code, which solves the full system of
polarized radiative transfer equations --- including Faraday
rotation and conversion --- coupled to the equation for
parallel transport of the polarization four-vector along
null geodesics in the Kerr spacetime \footnote{Our code is publicly available on \texttt{GitHub} \url{https://github.com/ValentinDeliyski/Mjolnir_GRRT}}.
%
All images are computed at $230$\,GHz, matching the \ac{EHT}
observing band, with the physical scales set by the M87$^*$
parameters.
%
To simulate realistic \ac{EHT} observations of our best-fit model
we employ the \texttt{ehtim} package~\cite{Chael_2018}
to generate mock interferometric data from the 2017 \ac{EHT}
array and reconstruct the polarized intensity distribution
via regularized maximum likelihood imaging.
 
The key novelty of our approach is the use of equilibrium
tori with non-constant specific
angular momentum distributions as the illuminating medium
for the \ac{GRRT} computation.
This entirely bypasses the need for costly \ac{GRMHD} time
evolutions of inconsistent initial data and allows for a
direct, controlled study of how the disk angular momentum
profile and the resulting disk morphology and thermodynamics
translate into observable quantities: total intensity, ring
morphology, brightness temperature, linear and circular
polarization fraction, \ac{EVPA}
pattern, and Faraday depth.
We identify one model (model A from our sample) that produces
total intensity images with a bright asymmetric ring of the
correct angular diameter and an integrated flux consistent
with \ac{EHT} measurements~\cite{EHTCIV}.
The polarization properties of our models are dominated by
Faraday rotation and conversion effects arising from the
ordered toroidal magnetic field.
In particular, we observe a significant level of circular
polarization, driven primarily by Faraday conversion from
linear to circular polarization, which can be compared to
the upper limits and constraints reported in~\cite{EHT_IX}.
 
The rest of this paper is organized as follows.
In Sec.~\ref{sec:Disk_models} we describe the equilibrium thick
disk models and the parameter space explored. 
To verify the stationarity of our solutions this section also includes a long-term, nonlinear stability test where one representative model is evolved using the \ac{GRMHD} code BHAC~\cite{Porth:2016rfi,Olivares:2019dsc} for $100$~orbital periods.
In Sec.~\ref{sec:GRRT} we present our polarized \ac{GRRT}
framework, covering geodesic integration, the polarized
radiative transfer equation and its numerical solution, and
the propagation of the polarization four-vector in vacuum.
In Sec.~\ref{sec:Results} we present and analyze the
resulting polarized images for all five models at two
observer inclinations, discuss the dependence of the
polarization properties on disk parameters, and present the
simulated \ac{EHT} reconstruction of model~A.
We summarize our conclusions in Sec.~\ref{sec:conclusions}. Finally, the paper contains two appendices describing, respectively,  the physical properties of the models and the global properties of the simulated images for the entire sample of disks.
Throughout this paper we use geometrized units with
$G = c = 1$, unless stated otherwise, and adopt the $(-,+,+,+)$ metric signature.

\section{Thick Disk Models}\label{sec:Disk_models}

\subsection{Equilibrium solutions}

To build equilibrium disk solutions, we follow the approach of \cite{Gimeno-Soler:2021ifv}, assuming both stationarity and axisymmetry. We neglect the self-gravity of the disk (test-fluid approximation) and consider that it is described within the framework of ideal MHD. We further assume that the fluid 4-velocity is $u^\mu=(u^t,0,0,u^\phi)$ (circular motion), that the torus is endowed with a purely toroidal magnetic field, and that the \ac{EOS} is a polytrope,
\begin{equation}
    p=K\rho^\Gamma \, ,
\end{equation}
where $p$ is the fluid (thermal) pressure, $\rho$ is the rest-mass density, and $K$ and $\Gamma$ are constants. Similarly, following~\cite{Komissarov:2006nz} we define an \ac{EOS}-equivalent for the magnetic part. To do so, it is convenient to define a magnetization parameter $\beta_{\mathrm{m}}=p/p_{\mathrm{m}}$, where $p_{\mathrm{m}}$ is the magnetic pressure. The magnetic \ac{EOS} then reads
\begin{equation}\label{mag_press_def}
    \tilde{p}_{\mathrm{m}}=K_{\mathrm{m}}\tilde{w}^q \, ,
\end{equation}
where $\tilde{p}_{\mathrm{m}}=\mathcal{L}p_{\mathrm{m}}$,
$\tilde{w}=\mathcal{L}w$, $w=\rho h$ ($h$ being the fluid specific enthalpy), and $K_{\mathrm{m}}$ and $q$ are constants.
The geometrical quantity $\mathcal{L}$ is defined in terms of the Kerr metric functions as $\mathcal{L}=g_{t\phi}^2-g_{tt}g_{\phi\phi}$.
We fix $\Gamma=q=4/3$, and the density at the center of the disk to $\rho_{\mathrm{c}}=1$. Since the
spacetime is independent of the fluid variables in the test-fluid approximation, this choice
carries no physical content and the solutions can be rescaled a posteriori by an arbitrary density scale, while the length and time scales are fixed by the mass of M87*, for which we take $M=6.5\times10^9\,M_\odot$ \cite{EventHorizonTelescope:2019ggy}. For each model, we rescale the rest-mass density by a factor such that the total flux lies within the 500 -- 600 mJy range. We choose the magnetization parameter at the center of the disk $\beta_{\mathrm{m,c}}\equiv(p/p_{\mathrm{m}})_{\mathrm{c}}$ to be 10 (weakly magnetized).

We first define the angular momentum in the equatorial plane and then determine its distribution outside of this plane by constructing von Zeipel cylinders (surfaces of constant angular velocity, which coincide with surfaces of constant specific angular momentum for a barotropic \ac{EOS}). At the equatorial plane, $\theta=\pi/2$, we take the specific angular momentum distribution to be
\begin{align}\label{ell_profile}
    \ell\left(r,\frac{\pi}{2}\right)=\begin{cases}
        \ell_0\left(\frac{\ell_{\rm K}(r)}{\ell_{\rm K}(r_{\rm ms})}\right)^\alpha &{\rm for}\,r\geq r_{\rm ms} \\
        \ell_0 &{\rm for}\,r< r_{\rm ms}
    \end{cases} \, ,
\end{align}
where $\ell_0$ is a constant, $\ell_{\rm K}(r)$ is the Keplerian specific angular momentum, $r_{\rm ms}$ is the radius of the \ac{ISCO}, and $\alpha$ is a parameter that can take values between 0 and 1 (excluding the latter), corresponding to a constant angular momentum distribution and a purely Keplerian profile, respectively. Since the specific angular momentum is constant along the von Zeipel cylinders, we can obtain both $\ell(r,\theta)$ and the total (gravitational plus centrifugal) potential $W(r,\theta)$ outside the equatorial plane from their equatorial values.



Integrating the equations of hydrostatic equilibrium with the two \ac{EOS} introduced above yields a single relation between the potential and the rest-mass density,
\begin{equation}
\resizebox{0.9\linewidth}{!}{$
    W-W_{\rm in}+\ln\left(1+\frac{\Gamma K}{\Gamma-1}\rho^{\Gamma-1}\right) + \frac{q}{q-1}K_{\mathrm{m}}\left(\mathcal{L}\rho h\right)^{q-1}=0\,$} ,
\end{equation}
where the subscript ``in'' denotes evaluation at the inner edge of the disk, $(r_{\rm in},\pi/2)$. Evaluating this expression at the center of the disk, where $\rho_{\mathrm{c}}$ and $\beta_{\mathrm{m,c}}$ are prescribed, determines the polytropic constant $K$, and from it the remaining central quantities and the polytropic constant of the magnetic \ac{EOS}, $K_{\mathrm{m}}$, can be computed. The rest-mass density distribution is then obtained by solving the same expression at every point of the grid with $W(r,\theta)<0$, setting $\rho=p=p_{\mathrm{m}}=0$ elsewhere.

The remaining freedom in the angular momentum distribution is the constant $\ell_0$, which we fix following \cite{Gimeno-Soler:2021ifv} by prescribing the potential gap between the center and the inner edge of the disk, $\Delta W=W_{\mathrm{c}}-W_{\rm in}$, as a fraction of its maximum possible value for the given $\alpha$. We consider models with both $W_{\rm cusp}<0$ and $W_{\rm cusp}>0$ (corresponding to models with $\ell_0 < \ell^*$ and $\ell_0 > \ell^*$, respectively. Where $\ell^*$ corresponds to the value of $\ell$ such that $W_{\rm cusp}=0$ for a given value of $\alpha$. This value corresponds to the Keplerian angular momentum at the radius of the marginally bound orbit $\ell_{\mathrm{mb}}$ for $\alpha = 0$). The resulting conditions, together with the location of the cusp, the inner edge and the center of the disk, are solved by bisection on a radial grid much denser than the one used to build the disk, as the potential can be very steep around the cusp and its value there can therefore be sensitive to small changes in $\ell_0$. The sample of models studied in this paper is reported in Table~\ref{tab_model_properties} in Appendix~\ref{Appendix Models}. 

\begin{figure*}[t]
    \centering
    \includegraphics[width=\linewidth]{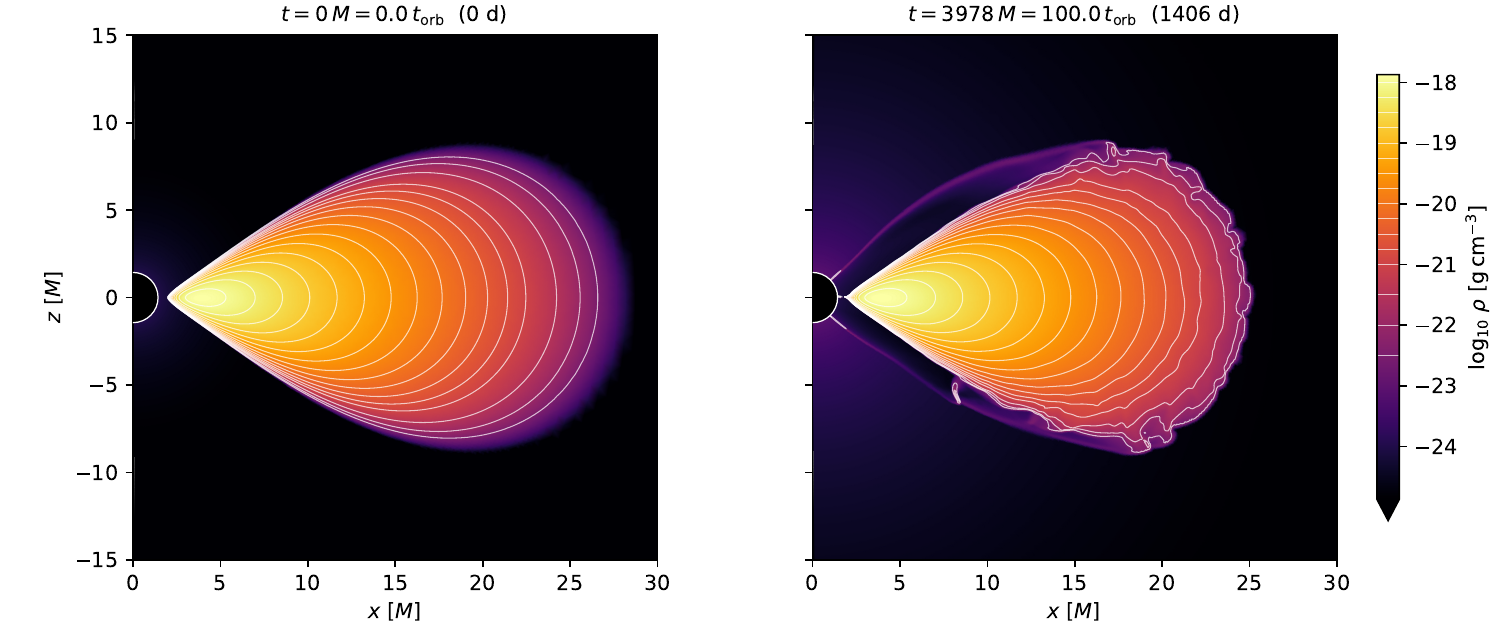}
    \caption{Logarithm of the rest-mass density in the meridional plane for model A. The left panel shows the initial configuration and the right panel the configuration after 100 orbital periods. Isocontours are shown as white lines, and the black disk at the origin marks the horizon.}
    \label{fig:rho_contours}
\end{figure*}

\subsection{Evolution}

To test the stationarity of our models, we evolve model A of Table~\ref{tab_model_properties} using \ac{BHAC} \cite{Porth:2016rfi,Olivares:2019dsc}. \ac{BHAC} is an open-source code that solves the general-relativistic MHD equations and has been widely used for the study of accreting black holes. We evolve model A for 100 orbital periods, up to $t=100\,t_{\rm orb}\simeq4248\,M$. \ac{BHAC} uses units $G=c=M=1$, and a factor $\sqrt{4\pi}$ is absorbed into the magnetic field, so that the magnetic pressure is $b^2/2$.

We interpolate the initial data bilinearly onto the \ac{BHAC} grid using \texttt{mod\_oneblock}. The interpolation is carried out in Boyer-Lindquist coordinates, in which the initial data are tabulated, on a grid of $N_r\times N_\theta=2492\times599$ points covering $r_+\le r\le147\,M$ and
$0\le\theta\le\pi$. Here, $r_+=M+\sqrt{M^2-a^2}$ is the outer event horizon of a Kerr black hole. 
We then perform the numerical evolution in \ac{MKS} coordinates, which are horizon-penetrating, unlike Boyer-Lindquist coordinates, in which we construct the disk solutions. The \ac{MKS} parameters are set to $R_0=0$ and $h=0$, so that the radial grid is logarithmic and the polar grid is uniform. Therefore, a coordinate transformation is performed for the 4-velocity, $u^\mu$, and for the magnetic field 4-vector, $b^\mu$.

The computational domain covers $r\in[1.213,\,148.4]\,M$ and $\theta\in[0,\pi]$, and the evolution is axisymmetric. The base grid has $256\times192$ cells, and we use three levels of adaptive mesh refinement. Blocks are refined according to the L\"ohner error estimator \cite{lohner_adaptive_1987} applied to the conserved rest-mass density, and the grid is updated every iteration. Moreover, a low-density atmosphere is set in the \ac{MKS} frame. The atmosphere is set to follow the Michel solution \cite{Michel:1972oeq}, and it is normalized so that its maximum density is $10^{-6}\rho_{\rm max}$. However, instead of the Michel pressure we set
$p_{\rm atm}=K\rho_{\rm atm}^{\Gamma}$, with the polytropic constant $K$ of
the torus, so that there is no entropy jump at the surface of the torus.

The time integration uses a second-order predictor-corrector type two-step scheme with \ac{CFL} factor 0.5. Fluxes are computed with the local Lax-Friedrichs (TVDLF) solver \cite{TOTH199682}, with the primitive variables reconstructed at the cell interfaces using the Koren limiter \cite{Koren1993}. The magnetic field is evolved on a staggered mesh with the upwind constrained-transport scheme of \cite{DelZanna:2007pk}. Since the initial models are isentropic, we do not use the energy equation to recover the primitive variables and instead resort to an entropy based inversion. At both radial boundaries the variables are copied into the ghost cells without allowing inflow, except that at the outer boundary the Michel atmosphere is imposed wherever the flow is directed inwards. At the polar axes we use reflecting boundary conditions.

In Fig.~\ref{fig:rho_contours} we show the logarithm of the rest-mass density rescaled by a factor of $\rho_{\mathrm{c}}=8.32\times10^{-17}$ in geometrized units in the meridional plane for model A at $t=0$ and after 100 orbital periods $t=100\,t_{\rm orb}$. We conclude that the bulk of the disk remains unchanged, as the isodensity contours in the inner and intermediate regions maintain the structure of the initial ones, and the maximum of the rest-mass density differs from its initial value by $\lesssim 3\%$. Noticeable differences appear only in the outermost, low-density layers of the disk, at densities $\lesssim10^{-3}\rho_{\rm max}$, where the disk surface becomes slightly irregular, most likely as a result of its interaction with the infalling atmosphere. Since these layers contain $\approx0.6\%$ of the rest mass of the disk, we conclude that model A remains stationary over the 100 orbital periods of the evolution.

\section{Radiative Transfer}\label{sec:GRRT}

Producing simulated images of the black hole and its surrounding medium requires one to solve for the radiation field emitted from the accretion disk, and how it gets transported to a distant observer. This problem can be conceptually split into two separate regimes:

\begin{itemize}

    \item The interaction of the radiation field with the plasma environment of the accretion disk. This models the emission mechanism as well as the process of absorption, scattering and Faraday rotation / conversion. 

    \item The interaction of the radiation field with the background spacetime. This models the gravitational effects on the frequency, intensity and polarization state of the radiation field.
    
\end{itemize}

These regimes are governed by the equation of polarized radiative transfer and parallel transport, respectively. Solving them requires specifying the path that the radiation takes to reach the observer. This is done by specifying a reference null geodesic, which connects the observer with the emitting region. 

\subsection{Propagating the reference geodesic}

The most convenient way to specify a reference geodesic, along which to solve for the radiation field that reaches a given observer, is backward ray-tracing. We start by defining the local observer basis,
\begin{subequations}
    \begin{equation}\label{Tetrad_definition}
    \begin{aligned}
        e_{(t)} &= \zeta\left[\partial_t +\sigma\partial_\phi\right],&\quad 
        e_{(r)} &= \frac{1}{\sqrt{g_{rr}}}\partial_r,\\
        e_{(\theta)} &= \frac{1}{\sqrt{g_{\theta\theta}}}\partial_\theta, &\quad 
        e_{(\phi)} &= \frac{1}{\sqrt{g_{\phi\phi}}} \partial_\phi,
    \end{aligned}
    \end{equation}
    \begin{equation}
            \zeta = \sqrt{\frac{g_{\phi\phi}}{g_{t\phi}^2 - g_{tt}g_{\phi\phi}}}, \quad \sigma =-\frac{g_{t\phi}}{g_{\phi\phi}}\zeta.
    \end{equation}
\end{subequations}
in which we decompose the four-momentum $k^\mu$ of an arriving geodesic as $k^{(a)} = \eta^{(a)(b)}e_{(b)}^\mu k_\mu$,
\begin{equation}
    \begin{aligned}
        k^{(t)} &= \zeta E - \sigma L_z,
        &\quad k^{(r)} &= \frac{k_r}{\sqrt{g_{rr}}},\\
        k^{(\theta)} &= \frac{k_\theta}{\sqrt{g_{\theta\theta}}},
        &\quad k^{(\phi)}   &= \frac{L_z}{\sqrt{g_{\phi\phi}}}.
    \end{aligned}
\end{equation}
Here $E = - k_t$ and $L_z = k_\phi$ are the energy and azimuthal angular momentum of the geodesic. We can use the components $k^{(a)}$ to define the celestial coordinates $\{\alpha, \beta\}$ via the relation
\begin{equation}
\begin{aligned}  
    &k^{(\phi)} = k^{(t)}\sin\alpha_\text{rel}\cos\delta_\text{rel},\\
    &k^{(r)} = k^{(t)}\cos\alpha_\text{rel}\cos\delta_\text{rel},\\ 
    &k^{(\theta)} = k^{(t)}\sin\delta_\text{rel}.
\end{aligned}
\end{equation}
Inverting the above expressions we can obtain the momentum $k_\mu$ as a function of the celestial coordinates
\begin{equation}\label{init_condition_geodesic}
\begin{aligned}
    E &= k^{(t)}\left(\frac{1 + \sigma\sqrt{g_{\phi\phi}}\sin\alpha_\text{rel}\cos\delta_\text{rel}}{\zeta}\right),\\
    k_r &= k^{(t)}\sqrt{g_{rr}}\cos\alpha_\text{rel}\cos\delta_\text{rel},\\
    k_\theta &= k^{(t)}\sqrt{g_{\theta\theta}}\sin\delta_\text{rel},\\
    k_\phi &= k^{(t)}\sqrt{g_{\phi\phi}}\sin\alpha_\text{rel}\cos\delta_\text{rel}.
\end{aligned}
\end{equation}

\noindent The overall factor $k^{(t)}$ only rescales the photon energy and does not influence the geodesic. It can be removed by rescaling the affine parameter along the geodesic with the energy $\lambda \rightarrow \lambda E$. For any given celestial coordinates $\{\alpha_\text{rel}, \delta_\text{rel}\}$, equations (\ref{init_condition_geodesic}) are taken as initial conditions at $\lambda =  0$ of a null geodesic at the observer, which we integrate back towards the central black hole (for negative values of $\lambda$). This reference geodesic will either fall into the black hole, or scatter to infinity. Whenever either event happens, we terminate the integration and proceed to propagating the radiation field along this geodesic, forward towards the observer.

\subsection{Propagating the radiation field through the plasma medium}

When describing matter interactions, it is convenient to represent the radiation field with Lorentz invariant Stokes parameters $\mathcal{S} = \{\mathcal{I}, \mathcal{Q}, \mathcal{U}, \mathcal{V}\}$, which represent the intensity of the total radiation field along with its polarized components, and are solutions to the radiative transfer equation,
\begin{equation}\label{rad_transfer_eq}
    \resizebox{0.9\linewidth}{!}{$\frac{d}{d\lambda}
    \begin{bmatrix}
        \mathcal{I}\\
        \mathcal{Q}\\
        \mathcal{U}\\
        \mathcal{V}
    \end{bmatrix} = 
    \begin{bmatrix}
        \mathcal{J}_\mathbf{I}\\
        \mathcal{J}_\mathbf{Q}\\
        \mathcal{J}_\mathbf{U}\\
        \mathcal{J}_\mathbf{V}
    \end{bmatrix} -
    \begin{bmatrix}
        \alpha_\mathbf{I} & \alpha_\mathbf{Q} & \alpha_\mathbf{U} & \alpha_\mathbf{V}\\
        \alpha_\mathbf{Q} & \alpha_\mathbf{I} & \rho_\mathbf{V} & -\rho_\mathbf{U}\\
        \alpha_\mathbf{U} & -\rho_\mathbf{V} & \alpha_\mathbf{I} & \rho_\mathbf{Q}\\
        \alpha_\mathbf{V} & \rho_\mathbf{U} & -\rho_\mathbf{Q} & \alpha_\mathbf{I}
    \end{bmatrix}
    \begin{bmatrix}
        \mathcal{I}\\
        \mathcal{Q}\\
        \mathcal{U}\\
        \mathcal{V}
    \end{bmatrix}$}.
\end{equation}

\noindent Here, we label with $\lambda$ the affine parameter along the reference geodesic, while with $\mathcal{J}_\mathbf{S}$, $\alpha_\mathbf{S}$ and $\rho_\mathbf{S}$ the Lorentz invariant emissivities, absorption functions and Faraday rotativities / conversion functions, respectively. They are related to the corresponding specific quantities via the expressions
\begin{equation}
    \mathcal{S} = \frac{S_\nu}{\nu^3},\quad \mathcal{J}_\mathbf{S} = \frac{j_{\nu}^S}{\nu^2},\quad \alpha_\mathbf{S} = \nu\alpha_\nu^S, \quad \rho_\mathbf{S} = \nu\rho_\nu^S,
\end{equation}  
\noindent where $\nu$ denotes the frequency of the radiation in the local rest frame of the emitting plasma. To determine the analytical form of $\{j_\nu^S, \alpha_\nu^S, \rho_\nu^S\}$, one must first specify the emission mechanism and thermodynamic state of the medium. We concern ourselves with modeling the radio observations of the \ac{EHT} Collaboration at 230 GHz, where the radiation field is dominated by synchrotron emission. Furthermore, the disk models we consider are in equilibrium, which implies a relativistic Maxwellian ensemble. The emission functions $j^S_\nu$ for single relativistic particles in a magnetic field have been analytically derived in the classical work \cite{Westfold_1959}, but integrating this result over a thermal ensemble of particles is generally done numerically \cite{Pandya_2018}. Multiple studies have performed this integration and propose analytical fitting formulas, which approximate the thermal synchrotron emissivities and Faraday functions over a wide range of frequencies and temperatures \cite{Jones_1977, Shcherbakov_2008, Dexter_2016, Marszewski_2021}. We adopt the updated expressions from \cite{Marszewski_2021} for $\{j_\nu^S, \rho_\nu^S\}$ and compute the absorption functions $\alpha_\nu^S$ from Kirchhoff's law,
\begin{equation}
    j_\nu^S = B_\nu(T)\alpha_\nu^S,
\end{equation}
\noindent where $B_\nu(T)$ is the Planck function, evaluated at the local temperature $T$ and frequency $\nu$. Having specified the emission model, we integrate numerically equation \eqref{rad_transfer_eq} forwards along the reference geodesic. There are multiple numerical schemes \cite{Janett_2017, Janett_2017_2, Rad_transfer_thesis} and publicly available codes \cite{Raptor_II, Ipole, Aimar_2024}, adapted to solving this ODE system. Our code implements the approach, inspired by the analytical solution for constant coefficients, presented in \cite{Deglinnocenti1985} and extended in \cite{Ipole}, as well as an adaptive Runge-Kutta scheme of order 7 \cite{Fehlberg1968}\footnote{We have compared the performance of the two methods. They mainly differ in how they handle regions with negligible emission and large Faraday coefficients. We find that for the simulation, presented on figures \ref{fig:Model_A_Stokes_I} - \ref{fig:Model_A_Faraday_depths_17_deg}, the regions in which $I_\nu > 10^{-10} \max I_\nu$ show a relative deviation of no more than $0.6\%$ in $I_\nu$ and $V_\nu$. The Stokes components $Q_\nu$ and $U_\nu$ show relative deviations $> 1$ for certain pixels near the photon ring, which we attribute to the radiative transfer equation \eqref{rad_transfer_eq} becoming numerically stiff in those regions (particularly due to the large Faraday coefficients). For this reason, the analytical method from \cite{Deglinnocenti1985} is preferred over explicit Runge-Kutta schemes. In practice those isolated discrepancies do not strongly influence the global polarization pattern, as we find a relative deviation in $m_\text{tot}$ (see Eq.~\eqref{m_tot_def}) between the two integrators of $\approx 0.2\%$. }.

\subsection{Propagating the radiation field through vacuum}

When the reference geodesic is outside the domain of the accretion disk, only the background spacetime affects the propagation of the radiation field. Describing this interaction is most conveniently done by defining a complex spacelike polarization four-vector $f^\mu$, which is parallel transported along the reference geodesic,
\begin{equation}\label{parallel_eq}
    k^\nu\nabla_\nu f^\mu = 0,
\end{equation}
\noindent subject to the constraint $f^\mu k_\mu = 0$. Here we label with $k_\mu$ the four-momentum of the reference geodesic. Thus defined, the polarization vector does not encode the total intensity of the radiation field. It is therefore necessary to keep track of the invariant total intensity $\mathcal{I}$ and polarization fraction $p$,
\begin{equation}
    p = \frac{\sqrt{Q_\nu^2 + U_\nu^2 + V_\nu^2}}{I_\nu}\le 1,
\end{equation}
\noindent both of which are preserved during the vacuum propagation steps.

\subsection{Mapping between the two radiation field representations}

Whenever the reference geodesic is inside the accretion disk, equations \eqref{rad_transfer_eq} and \eqref{parallel_eq} must be treated as a coupled system and integrated simultaneously. This requires one to define a transformation between the Stokes parameters $S$ and the polarization four-vector $f^\mu$. We adopt the convention laid out in \cite{Raptor_II}, where one defines a local tetrad frame, adapted to the reference geodesic, magnetic field $b^\mu$ and emitting particle four-velocity $u^\mu$ as \footnote{When the magnetic field vector $b^\mu$ is not available (the reference geodesic is outside the disk), we substitute it for a spatial four-vector pointing along the local north in the \ac{ZAMO} frame. This aligns the tetrad with the IAU/IEEE observer convention.}
\begin{subequations}
    \begin{equation}
        e^\mu_{(t)} = u^\mu
    \end{equation}
    \begin{equation}
        e^\mu_{(K)} = \frac{k^\mu}{\omega} - u^\mu
    \end{equation}    
    \begin{equation}
        e^\mu_{(\parallel)} = \frac{b^\mu + \beta e^\mu_{(t)} - Ce^\mu_{(K)}}{\mathcal{N}}
    \end{equation}    
    \begin{equation}
        e^\mu_{(\perp)} = \frac{\epsilon^{\mu\nu\kappa\gamma}u_\nu k_\kappa b_\gamma}{\omega\mathcal{N}},
    \end{equation}
\end{subequations}
\noindent where $\epsilon^{\mu\nu\kappa\gamma}$ is the Levi-Civita tensor and the quantities $\{\mathcal{N},\omega,\beta,C\}$ are given by the expressions
\begin{equation}
\begin{aligned}
\omega &= -k_\mu u^\mu, \quad& \beta &= u_\mu b^\mu,\\ 
C &= \frac{k_\mu b^\mu}{\omega} - \beta, \quad& \mathcal{N} &= \sqrt{b^2 + \beta^2 - C^2}\,.
\end{aligned}
\end{equation}
 Adapting the tetrad to the magnetic field in this way implies $j_\nu^U = 0$, $\alpha_\nu^U = 0$ and $\rho_\nu^U = 0$ \cite{Shcherbakov_2011}, and is the local frame in which the rest of the radiative transfer coefficients are standardly defined. The components of the local polarization four-vector are given by:
\begin{equation}
    f^{(\alpha)} = e_\mu^{(\alpha)}f^\mu = \begin{pmatrix}
        0\\
        f^{(1)}\\
        f^{(2)}\\
        0
    \end{pmatrix},
\end{equation}
\noindent where $\{f^{(1)}, f^{(2)}\}$ are the components of a unit vector, pointing along the electric field. They are connected to the Stokes parameters via the transformation $\mathcal{S}\rightarrow\{\mathcal{I}, p, f^\mu\}$ \cite{Raptor_II}\footnote{Note that in defining this relation, we implicitly fix the phase of the polarization vector, by demanding that $f^{(1)}\in \mathbb{R}$. This phase does not contain any physical information relevant to the present study, so this choice does not affect our conclusions.}:
\begin{equation}
    f^{(1)} = \sqrt{\frac{1 + \tilde{Q}}{2}},\quad  f^{(2)} = \begin{cases}
        1\,\,\qquad \text{if } f^{(1)} = 0,\\
        \frac{\tilde{U} - i\tilde{V}}{2f^{(1)}}\,\,\,\text{otherwise,}
    \end{cases}
\end{equation}
\noindent where $\tilde{S} = \mathcal{S} / \mathcal{I}$ are the relative Stokes parameters. The inverse transformation $\{\mathcal{I}, p, f^\mu\}\rightarrow\mathcal{S}$ is given by:
\begin{equation}\label{f_to_stokes}
    \mathcal{S} = \begin{pmatrix}
        \mathcal{I}\\
        \mathcal{Q}\\
        \mathcal{U}\\
        \mathcal{V}
    \end{pmatrix} = \mathcal{I}
    \begin{pmatrix}
        1\\
        p\textbf{Re}\big(f^{(1)}f^{(1)*} - f^{(2)}f^{(2)*}\big)\\
        p\textbf{Re}\big(f^{(1)}f^{(2)*} + f^{(2)}f^{(1)*}\big)\\
        p\textbf{Im}\big(f^{(1)}f^{(2)*} - f^{(2)}f^{(1)*}\big)
    \end{pmatrix}
\end{equation}
Our numerical implementation solves for the radiation field inside the accretion disk in two steps. At each point along the reference geodesic, we first solve the radiative transfer equation \eqref{rad_transfer_eq}\footnote{The initial condition for the Stokes parameters is set to zero on the celestial sphere / black hole horizon. Thus at every step along the reference geodesic there exists a well defined initial condition for integrating equation \eqref{rad_transfer_eq}.} to obtain the Stokes parameters at the $i + 1$ point $\bar{\mathcal{S}}_{i+1}$. The bar indicates that the effects of the background spacetime are not yet taken into account. Then we transform $\bar{\mathcal{S}}_{i + 1}$ to a polarization vector $f^\mu_{i}$ and use it as an initial condition at the $i$ point to solve the equation for parallel transport \eqref{parallel_eq} and obtain the full radiation field at the $i+1$ point $\{\mathcal{I}, p, f^\mu\}_{i+1}$. We can then use the transformation \eqref{f_to_stokes} to obtain the full set of Stokes parameters at the $i + 1$ point. When the reference geodesic exits the accretion disk, we take the values of the Stokes parameters from the previous step as initial conditions for integrating the equation for parallel transport \eqref{parallel_eq} until either the geodesic enters the disk again, or reaches the observer.

\section{Results}\label{sec:Results}

We turn now to discuss our results. In this section we present polarized images of selected equilibrium models of thick, magnetized accretion disks (cf.~Table \ref{tab_model_properties}). Each simulation was performed by discretizing the observer's screen into a 1024 x 1024 grid of pixels, to each of which we prescribe a unique reference geodesic via the expressions (\ref{init_condition_geodesic}). We then integrate the geodesic, starting from the observer until the geodesic either falls into the black hole, or reaches the celestial sphere. After this we integrate the system of equations (\ref{rad_transfer_eq}) and (\ref{parallel_eq}), with an initial condition $\mathcal{S} = 0$ forward along the geodesic, until reaching the observer. For each simulation we fix the observer at a radial distance in Boyer-Lindquist coordinates $r_\text{obs} = 10^{4}M$.

We have generated a large number of models for this study (see Appendix~\ref{Appendix Models}). In order to not overburden the text, we concentrate on five representative examples. We label the models $\{\textbf{A}, \textbf{B}, \textbf{C}, \textbf{D}, \textbf{E}\}$, and give their parameters in Table \ref{tab_model_properties} in Appendix~\ref{Appendix Models}. We have chosen them such that model \textbf{A} has an apparent flux and linear polarization profile close to those of M87*. Models \textbf{B} and \textbf{C} share the same angular momentum profile as model \textbf{A} but differ in the disk's potential gap $\Delta W$, while models \textbf{D} and \textbf{E} differ from model \textbf{A} by their angular momentum profile. To facilitate comparison between them, we further choose the central disk density $\rho_{\mathrm{c}}$ of each model to be such that the resulting image has an apparent flux of $\approx 500 - 600$ mJy, as reported by the \ac{EHT} Collaboration for M87* \cite{Akiyama_2019}.

\subsection{Defining polarized observables}

To visualize the polarization pattern of the image we define the \ac{EVPA}, which describes the orientation of the linearly polarized component of the radiation field, projected on the observer's screen, and the linear polarization fraction LP. They are computed from the Stokes parameters as
\begin{subequations}
    \begin{equation}\label{EVPA_def}
        \text{EVPA} = \frac{1}{2}\arctan\frac{U_\nu}{Q_\nu}\,,
    \end{equation}
    \begin{equation}\label{LP_def}
        \text{LP} = \frac{\sqrt{Q_\nu^2 + U_\nu^2}}{I_\nu}\,.
    \end{equation}
\end{subequations}
Synchrotron emission in the ultra-relativistic limit is inherently highly polarized. Thus the LP fraction is useful to visualize the strength of depolarizing effects occurring inside the emission medium. One shortcoming of this quantity is that it is not particularly useful for visualizing the actual intensity distribution of the simulated image. This is because the regions of extremely low $I_\nu$ correspond to photons that pass through the least dense outer regions of the disk and do not accumulate significant depolarizing effects. The result is that these regions have an LP fraction of $\approx 90\%$, but do not contribute significantly to the observed flux. This can be corrected by further introducing the intensity-weighted linear polarization fraction $\textbf{LP}_\text{I}$, 
\begin{equation}\label{LPI_def}
    \textbf{LP}_\text{I} = \frac{I_\nu}{\max I_\nu} \text{LP} = \frac{\sqrt{Q_\nu^2 + U_\nu^2}}{\max I_\nu},
\end{equation}
\noindent where $\max I_\nu$ denotes the maximum intensity across the image. This quantity now captures the significance of depolarizing effects inside the emission medium, while also tracking the intensity distribution across the image.

The $\textbf{LP}_\text{I}$ alone, while very useful, does not capture the full polarization state of the image. For this we must also quantify the circularly polarized component. We do this by introducing the circular polarization fraction $\textbf{CP}_\text{I}$
\begin{equation}\label{m_pol_def}
    \textbf{CP}_\text{I} = \frac{V_\nu}{\max I_\nu}.
\end{equation}
\noindent We note that unlike the $\textbf{LP}_\text{I}$, the $\textbf{CP}_\text{I}$ can take on negative values, which correspond to left-handed circular polarization, while positive values correspond to right-handed circular
polarization.

The above introduced quantities all describe the polarization state locally (i.e.~only for a given pixel). It is useful to introduce global quantities, which quantify the polarization state of the entire image. We can define two such quantities for both the linearly and circularly polarized components of the image -- the \textit{total} and \textit{net} fractional polarizations. We define the global linear polarization quantities following \cite{Aimar_2024},
\begin{subequations}
    \begin{equation}\label{m_tot_def}
        m_\text{tot} = \left[\frac{1}{\max I_\nu}\int I_\nu\,d\Omega\right]^{-1}\int\textbf{LP}_\text{I}\,d\Omega,
    \end{equation}
    \begin{equation}
        Q_\text{net} = \int Q_\nu\,d\Omega, \quad U_\text{net} = \int U_\nu\,d\Omega,
    \end{equation}
    \begin{equation}\label{m_net_def}
        m_\text{net} = \left[\int I_\nu\,d\Omega\right]^{-1}\sqrt{Q_\text{net}^2 + U_\text{net}^2},
    \end{equation}
\end{subequations}

\noindent where the integrals are taken over the image. The total fractional linear polarization $m_\text{tot}$ quantifies what portion of the image's emitting region is linearly polarized, while $m_\text{net}$ quantifies weather the image has a preferred polarization orientation. The total and net circular polarization $\{\mathcal{V}_\text{tot}, \mathcal{V}_\text{net}\}$ fractions are defined analogously \cite{Akiyama_2023},
\begin{subequations}
    \begin{equation}\label{V_tot_def}
        \mathcal{V}_\text{tot} =\left[\int I_\nu\,d\Omega\right]^{-1}\int|V_\nu|\,d\Omega,
    \end{equation}
    \begin{equation}\label{V_net_def}
        \mathcal{V}_\text{net} = \left[\int I_\nu\,d\Omega\right]^{-1}\int V_\nu\,d\Omega.
    \end{equation} 
\end{subequations}

\subsection{Ray tracing simulations}

\begin{figure*}[!t]
    \centering
    \includegraphics[width=0.43\textwidth]{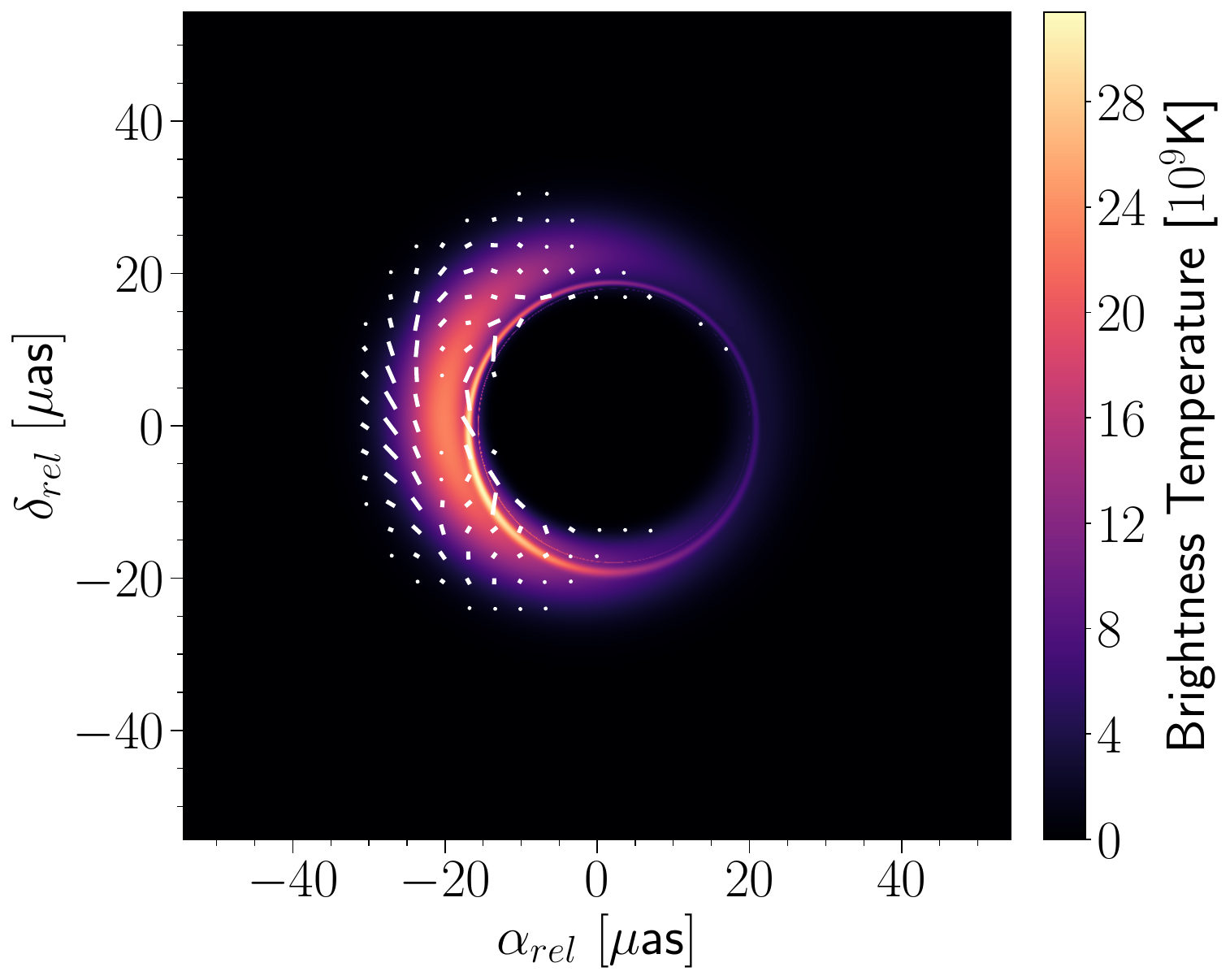}    
    \includegraphics[width=0.43\textwidth]{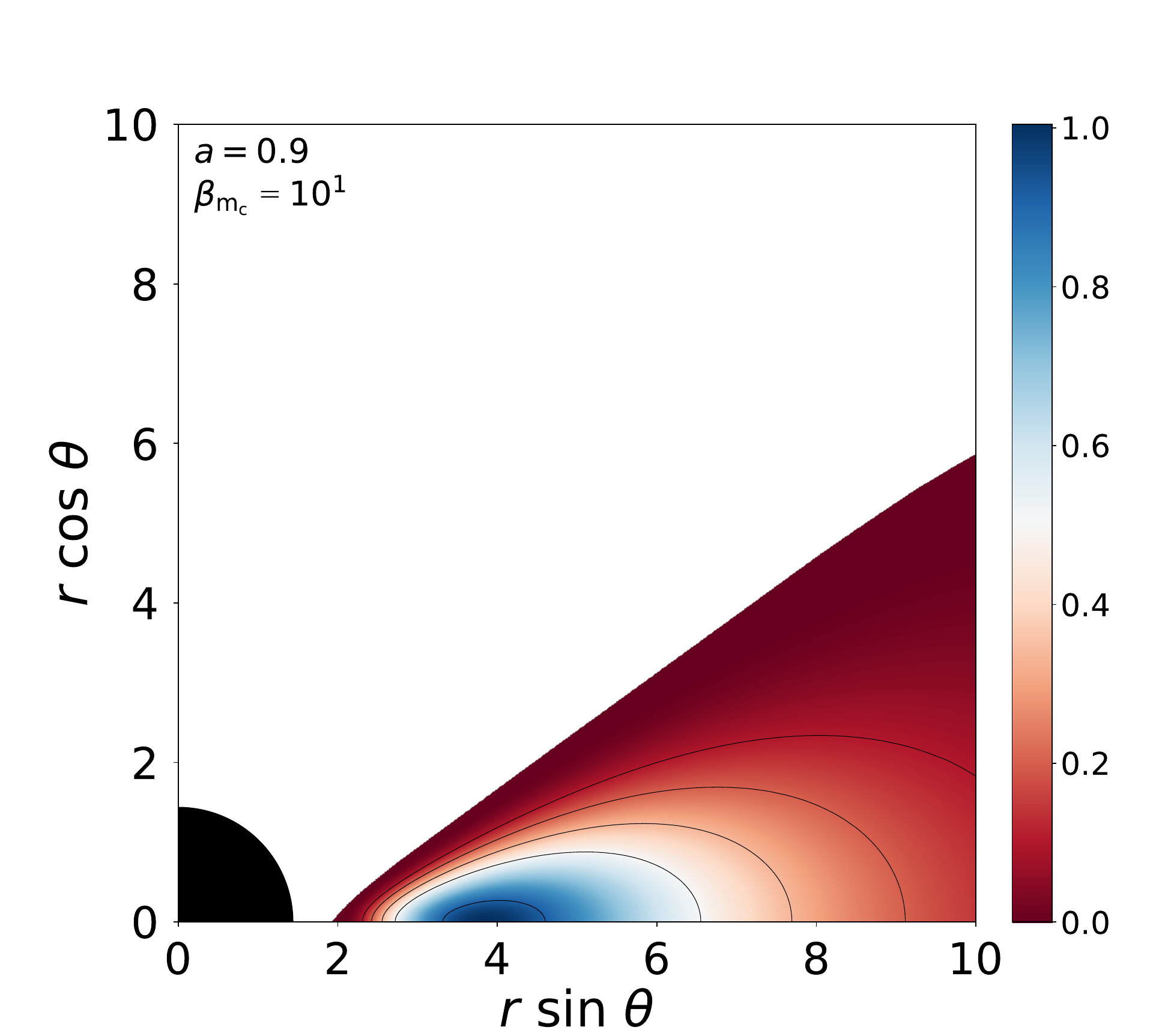}    
    \caption{\small Simulated image of model \textbf{A} at an observer inclination of $17$ deg. The left panel shows the total intensity $I_\nu$ with overlaid polarization ticks. The right panel shows the meridional slice of the accretion disk, with a colormap denoting the density variation with respect to the center. The total flux $F_\nu$ of the image at 230 GHz is $F_\nu = 560.2$ mJy.}\label{fig:Model_A_Stokes_I}
\end{figure*} 

\begin{figure*}[!t]
    \centering
    \includegraphics[width=0.43\textwidth]{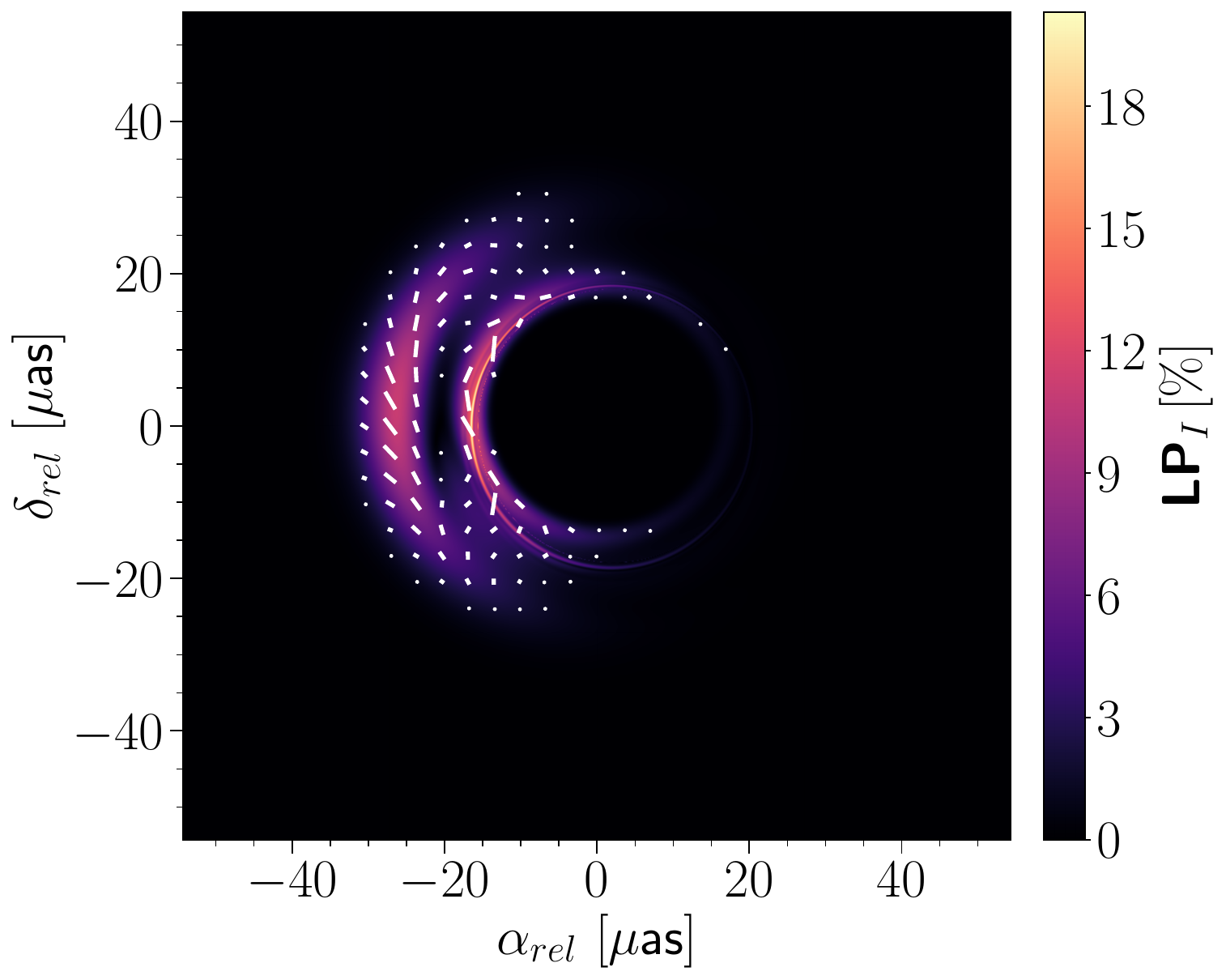}    
    \includegraphics[width=0.45\textwidth]{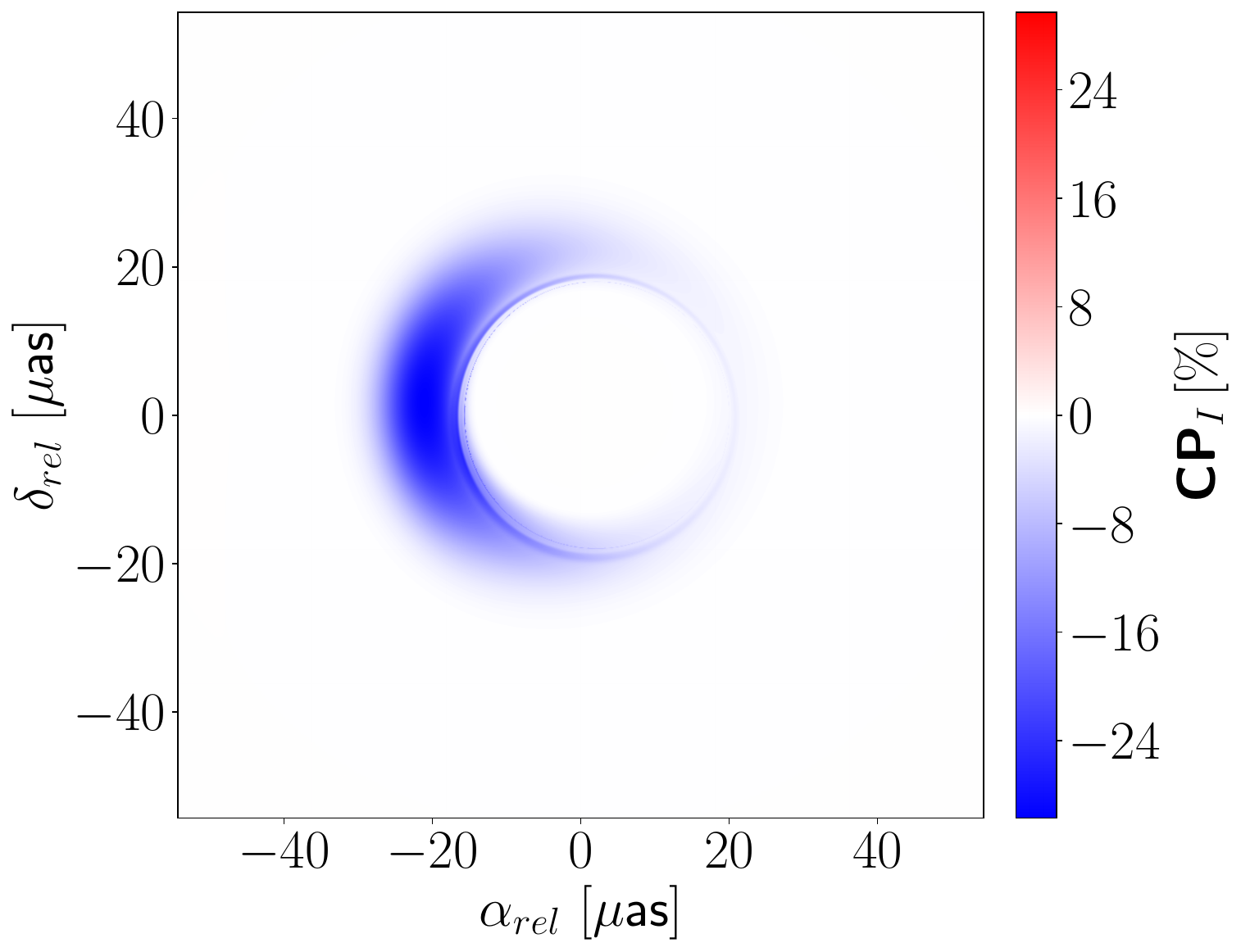}    
    \caption{\small Simulated image of model \textbf{A} at an observer inclination of $17$ deg. The left panel shows the $\textbf{LP}_\text{I}$ fraction, while the right panel shows the $\textbf{CP}_\text{I}$. The global polarization properties of the image are $m_\text{tot} = 13.06\,\%$,$\,$ $m_\text{net} = 0.035\,\%$,$\,$ $\mathcal{V}_\text{tot} \approx -\mathcal{V}_\text{net}\approx 27.15\,\%$.}\label{fig:Model_A_LPI_CPI}
\end{figure*} 

Figures \ref{fig:Model_A_Stokes_I} and \ref{fig:Model_A_LPI_CPI} show our results for model \textbf{A} at an observer inclination of $17^\circ$. The left panel of figure \ref{fig:Model_A_Stokes_I} shows the total intensity $I_\nu$ across the image with polarization ticks that track the \ac{EVPA}, Eq.~\eqref{EVPA_def}. The right panel shows the meridional slice of the accretion disk, with a colormap denoting the rest-mass density variation with respect to the center. The polarized flux from this model is shown on figure \ref{fig:Model_A_LPI_CPI}, where the left panel shows the $\textbf{LP}_\text{I}$ across the image, and the right panel shows the $\textbf{CP}_\text{I}$.

\begin{figure*}[!t]
    \centering
    \includegraphics[width=0.44\textwidth]{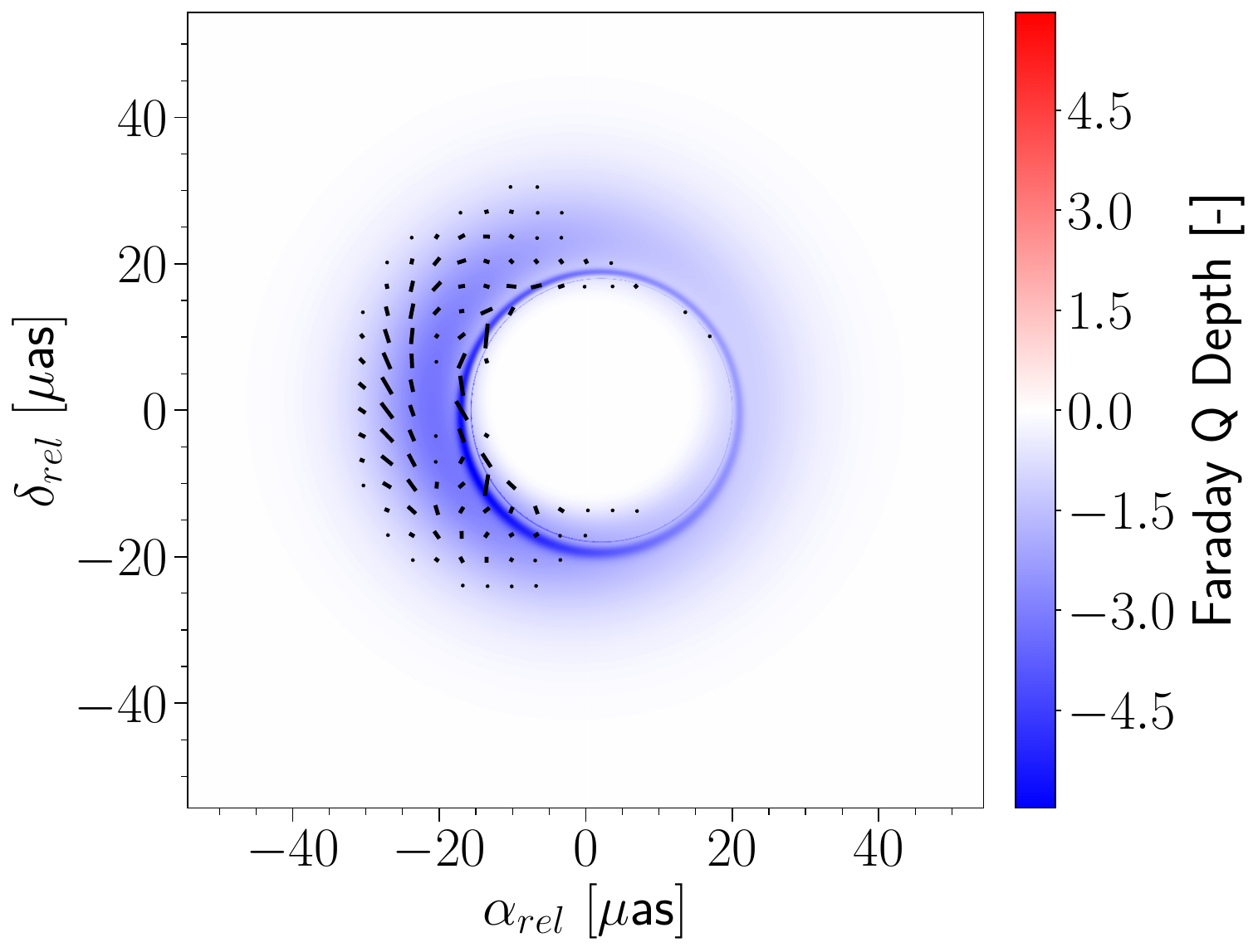}    
    \includegraphics[width=0.43\textwidth]{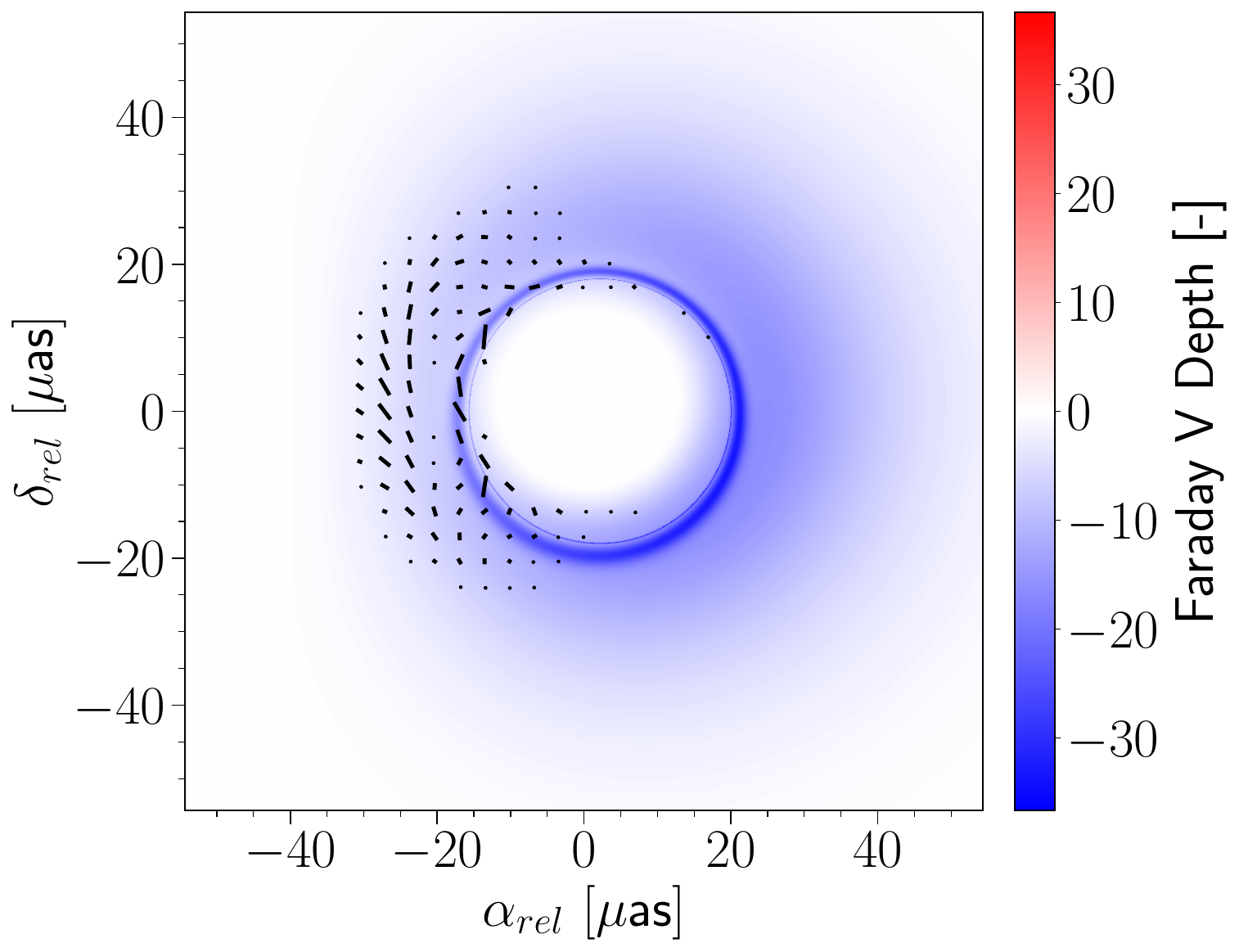}    
    \caption{\small Faraday depths $\{\tau_\textbf{Q}, \tau_\textbf{V}\}$ for model \textbf{A} at a $17^\circ$ observer inclination, with overlaid linear polarization ticks.}\label{fig:Model_A_Faraday_depths_17_deg}
\end{figure*}

We see from figure \ref{fig:Model_A_LPI_CPI} that even with the very high inherent linear polarization fraction of synchrotron emission, the $\textbf{LP}_\text{I}$ of model \textbf{A} is rather low. It peaks at $\approx 20\%$ around the photon ring and show an integrated value of $m_\text{tot}\approx13.9\,\%$. It is notable that the region of maximum total intensity $I_\nu$ shows a local minimum for the $\textbf{LP}_\text{I}$. At the same time there is a significant circularly polarized component to the image, with a $\mathcal{V}_\text{tot} \approx 27.15\,\%$, whose maximum coincides with that of the total intensity $I_\nu$. These non-trivial effects are entirely driven by Faraday rotation / conversion. To quantify them, we introduce the Faraday optical depths $\tau_\textbf{Q}$ and $\tau_\textbf{V}$, defined as:
\begin{equation}
    \tau_\textbf{Q} = \int_\gamma \rho_\textbf{Q} d\ell,\quad \tau_\textbf{V} = \int_\gamma \rho_\textbf{V} d\ell,
\end{equation}
\noindent where $\gamma$ denotes the reference geodesic path, $d\ell$ is the distance traveled along it and $\{\rho_\textbf{Q}, \rho_\textbf{V}\}$ are the non-zero Faraday functions, present in equation \eqref{rad_transfer_eq}. These optical depths are dimensionless quantities, for which values $\gg 1$ indicate strong depolarizing effects are present along the selected geodesic. Figure \ref{fig:Model_A_Faraday_depths_17_deg} shows the Faraday depths corresponding to figures \ref{fig:Model_A_Stokes_I} and \ref{fig:Model_A_LPI_CPI}.

\begin{figure*}[t]
    \centering
    \begin{subfigure}{0.44\textwidth}
        \centering
        \includegraphics[width=\textwidth]{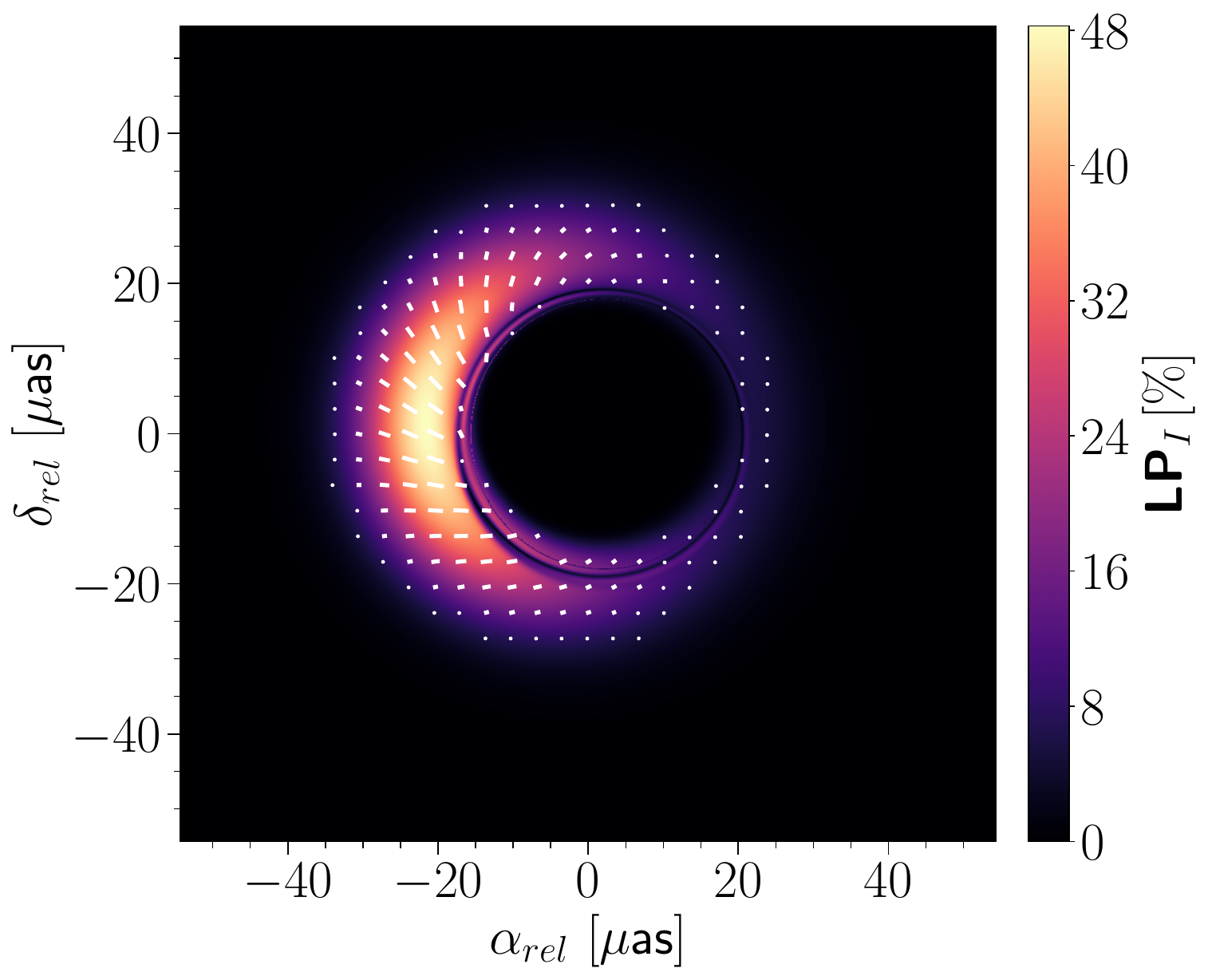}
        \caption{Model \textbf{B}}
        \vspace{0.2cm}
        $m_\text{total} \approx 64.93\, \%, \quad m_\text{net}\approx 0.157\,\%$
    \end{subfigure}
    \begin{subfigure}{0.46\textwidth}
        \centering
        \includegraphics[width=\textwidth]{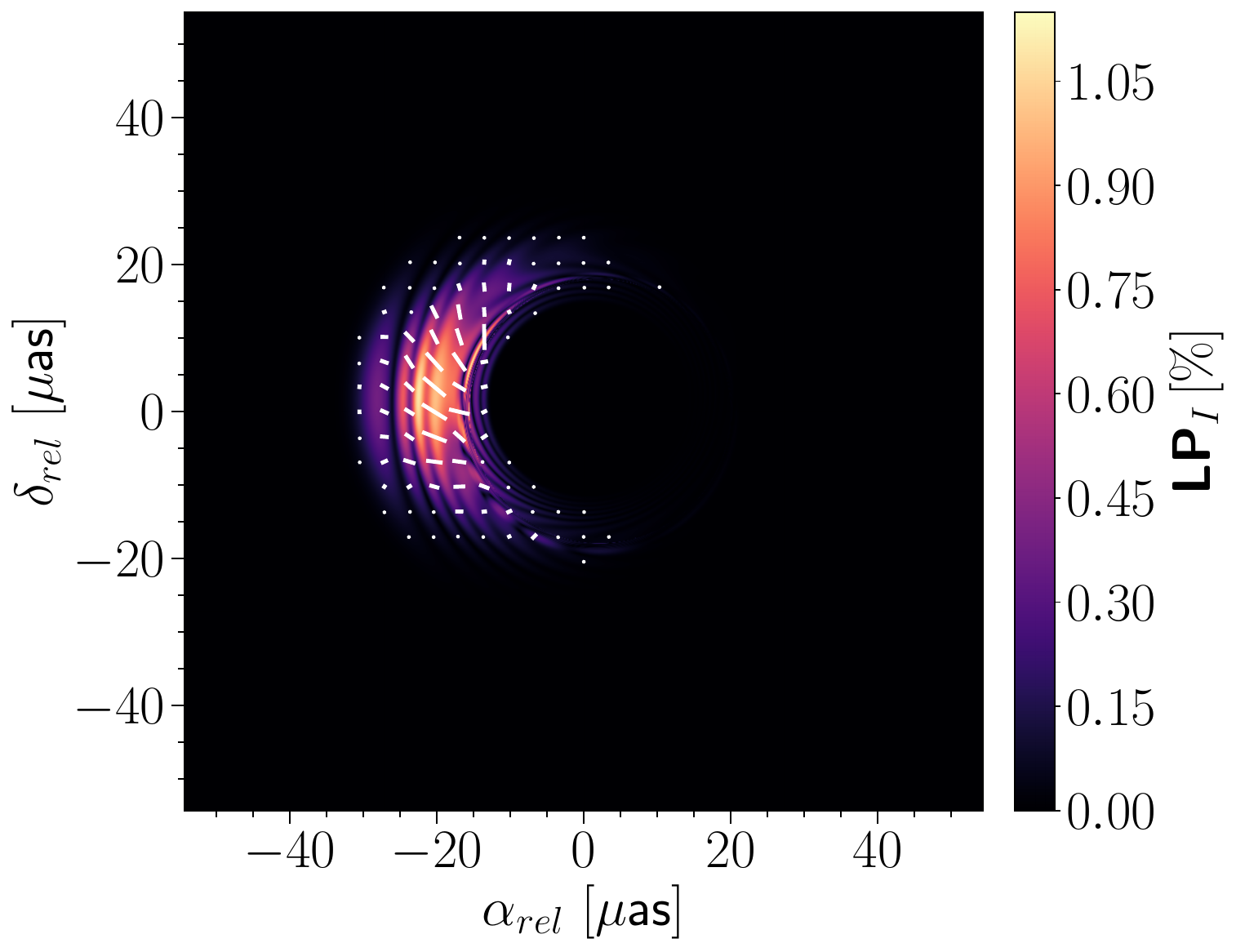}
        \caption{Model \textbf{C}}
        \vspace{0.2cm}
        $m_\text{total} \approx 0.671\, \%, \quad m_\text{net}\approx 0.002\,\%$
    \end{subfigure}
    \caption{\small The $\textbf{LP}_\text{I}$ for model \textbf{B} (left panel) and model \textbf{C} (right panel) at an observer inclination $i = 17^\circ$. The total fluxes for both models are $F_\nu = \{562.7,\,551.9\}$ mJy, respectively.}
    \label{fig:Model_B_C_LPI}
\end{figure*}

\begin{figure*}[t]
    \centering
    \begin{subfigure}{0.44\textwidth}
        \centering
        \includegraphics[width=\textwidth]{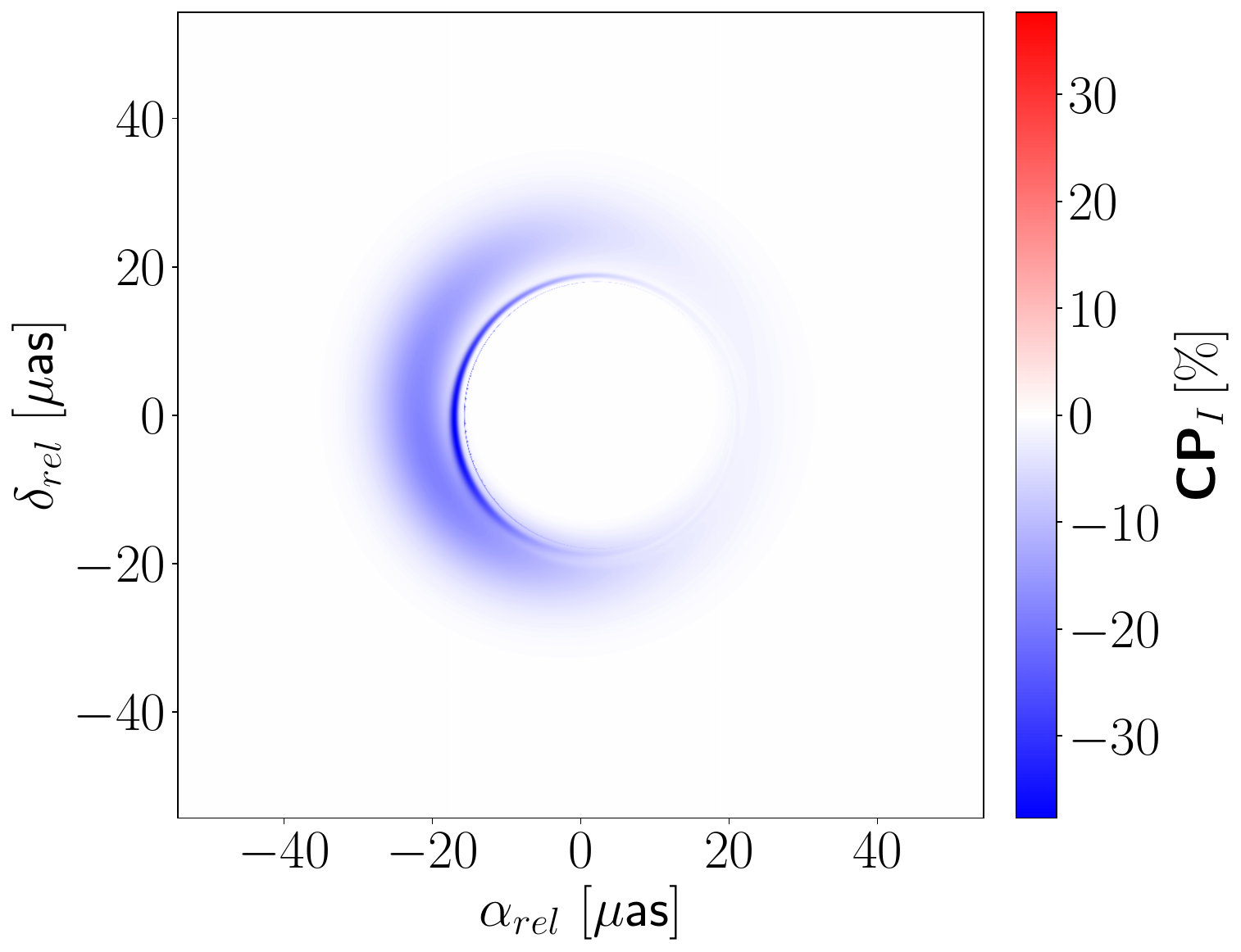}
        \caption{Model \textbf{B}}
        \vspace{0.2cm}
        $\mathcal{V}_\text{total} \approx 20.35\, \%, \quad \mathcal{V}_\text{net}\approx -20.35\,\%$
    \end{subfigure}
    \begin{subfigure}{0.44\textwidth}
        \centering
        \includegraphics[width=\textwidth]{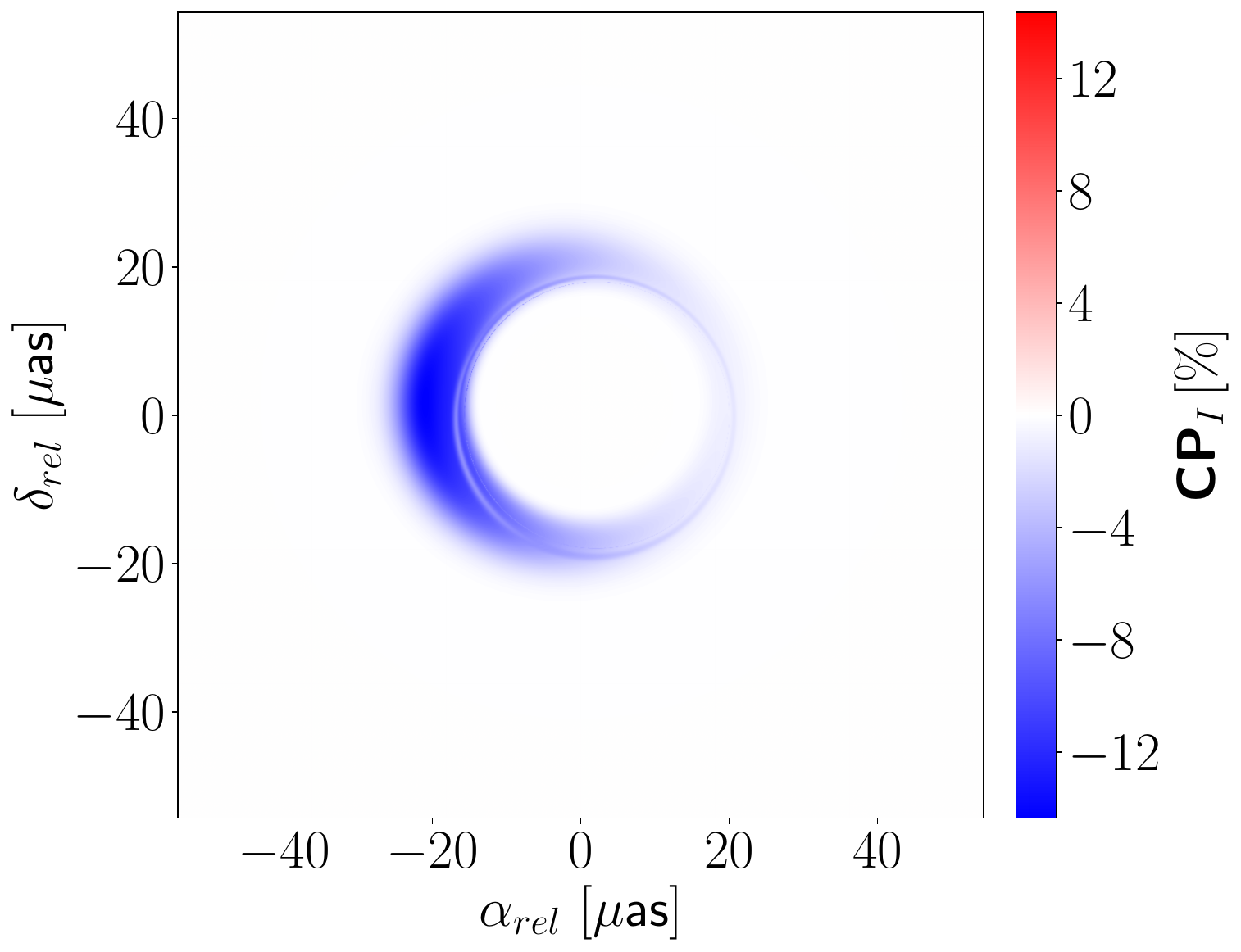}
        \caption{Model \textbf{C}}
        \vspace{0.2cm}
        $\mathcal{V}_\text{total} \approx 13.49\, \%, \quad \mathcal{V}_\text{net}\approx -13.49\,\%$
    \end{subfigure}
    \caption{\small The $\textbf{CP}_\text{I}$ for model \textbf{B} (left panel) and model \textbf{C} (right panel) at an observer inclination $i = 17^\circ$.}
    \label{fig:Model_B_C_CPI}
\end{figure*}

We see that the $\textbf{LP}_\text{I}$ local minimum on the approaching side of the disk coincides with the maximum of $\tau_\textbf{Q}$. Furthermore we see that the distribution of $\textbf{LP}_\text{I}$ and $\tau_\textbf{V}$ are inversely related. These two Faraday depths affect the polarization pattern differently. In particular, $\tau_\textbf{Q}$ couples the Stokes components $U$ and $V$. This, combined with the fact that the inherent circularly polarized emissivity $j_\textbf{V}$ of synchrotron radiation is very low, makes Faraday conversion $U \leftrightarrow V$ the main mechanism for generating circular polarization. A high $\tau_\textbf{Q}$ implies a large portion of the linearly polarized radiation gets converted to circular.

In order for this process to take place, the radiation field needs to already have a significant $U$ component. Given that we evolve the radiative transfer equation in the Stokes basis, where $\mathcal{J}_\mathbf{U} = 0$, the only way to generate a non-zero $U$ component is via parallel transport and Faraday rotation, the latter of which is the dominant effect in our simulations. Faraday rotation is controlled via $\rho_V$, and it couples the $Q$ component to $U$. At high $\tau_V$ this has both a depolarizing effect (as it effectively averages out the direction of linear polarization) and partially creates the conditions necessary for Faraday conversion to occur.

With this in mind, we see that the local minimum of $\textbf{LP}_\text{I}$ occurs due to a strong rotation process $Q \leftrightarrow U$ at moderate $\tau_V$, which is accompanied by a strong conversion process $U \leftrightarrow V$ at moderate $\tau_Q$. This process generates a strong circularly polarized component of the image in the vicinity of the $\textbf{LP}_\text{I}$ minimum (see figure \ref{fig:Model_A_LPI_CPI}). These Faraday effects are sensitive to the density, temperature and magnetic field of the emitting plasma. The authors in \cite{Marszewski_2021} give approximate fit functions for these coefficients in terms of the dimensionless variables $\{ \Theta_e, X\}$, where $\Theta_e$ is the dimensionless electron temperature $\Theta_e = k_BT / m_ec^2$ and $X$ is defined as
\begin{equation}
    X = \frac{\nu}{\nu_s},\quad \nu_s = \frac{2}{9}\nu_c\Theta^2_e\sin\theta,\quad \nu_c = \frac{eB}{2\pi m_ec^2}.
\end{equation}
The central regions of our models fall in the parameter range $\nu / \nu_c \gg 1$ and $\Theta_e\approx 10$. In this limit, the fit functions from \cite{Marszewski_2021} reduce to
\begin{equation}\label{rho_limit_1}
    \rho_Q\propto -\rho B^2\Theta_e,\quad \rho_V\propto\rho B\frac{\ln(2\Theta_e) -\gamma_E}{\Theta_e^2},
\end{equation}
\noindent where $\rho$ is the disk rest-mass density, $B$ is the magnetic field magnitude in the plasma frame, and $\gamma_E$ is the Euler-Mascheroni constant. Our models also prescribe the magnetic field in the plasma frame and temperature trough polytropic equations of state. In particular, from Eq.~\eqref{mag_press_def} it follows that $B\propto (\rho h)^{\Gamma/2}$. If we further assume the disk plasma to be an ideal gas with polytropic index $\Gamma$, we have that $T\propto \rho^{\Gamma-1}$. Substituting these relations into Eq.~\eqref{rho_limit_1}, we find
\begin{equation}\label{rho_density_scaling}
    \rho_Q\propto-h^{\Gamma}\rho^{2\Gamma},\quad \rho_V\propto h^\frac{\Gamma}{2}\rho^{3-\frac{3}{2}\Gamma}\left[\ln(2\Theta_e) -\gamma_E\right].
\end{equation}

For our chosen models with $\Gamma = 4 / 3$, both Faraday functions $\{\rho_Q,\rho_V\}$ (and thus depolarizing effects) increase with density. This can be seen in action with models \textbf{B} and \textbf{C} on figures \ref{fig:Model_B_C_LPI} and \ref{fig:Model_B_C_CPI}, whose central densities are $\approx 0.47$ times and $\approx 6.56$ times that of model \textbf{A} (see Table \ref{tab_model_properties}).

\begin{figure*}[t]
    \centering
    \begin{subfigure}{0.435\textwidth}
        \centering
        \includegraphics[width=\textwidth]{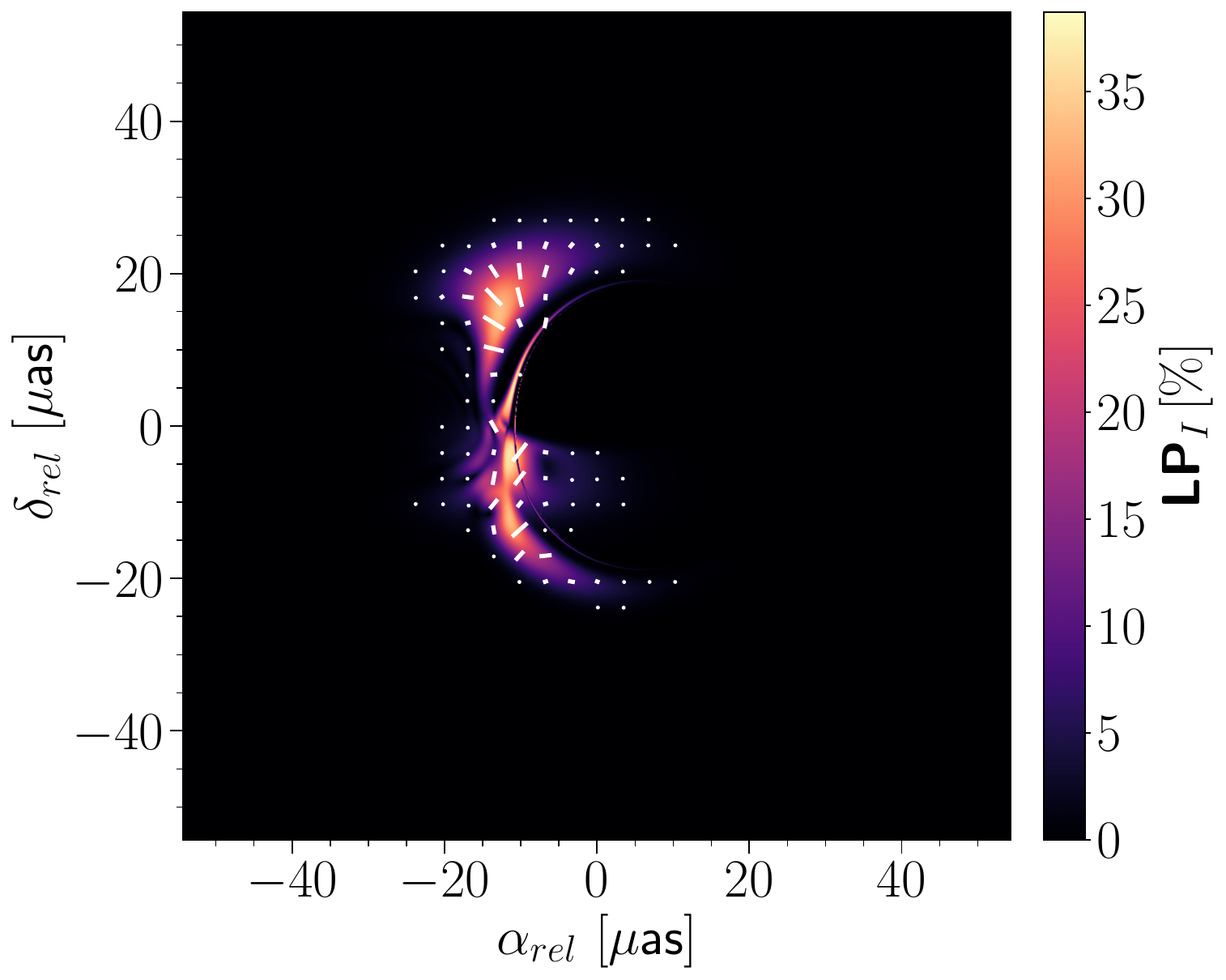}
        \caption{$m_\text{total} \approx 26.43\, \%, \quad m_\text{net}\approx 0.041\,\%$}
    \end{subfigure}
    \begin{subfigure}{0.45\textwidth}
        \centering
        \includegraphics[width=\textwidth]{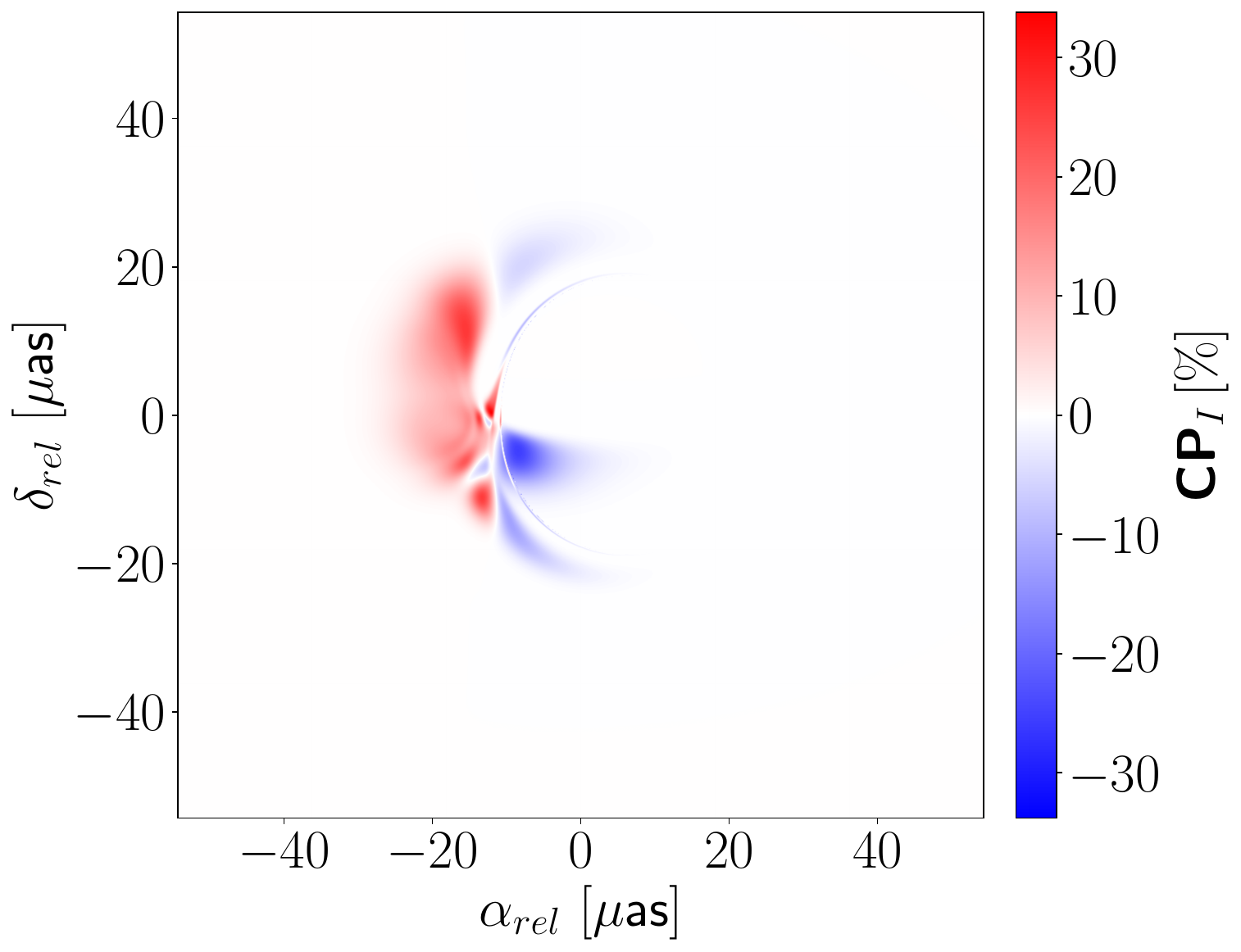}
        \caption{$\mathcal{V}_\text{total} \approx 19.08\, \%, \quad \mathcal{V}_\text{net}\approx 7.873\,\%$}
    \end{subfigure}

    \caption{\small The $\textbf{LP}_\text{I}$ (left panel) and $\textbf{CP}_\text{I}$ (right panel) for model \textbf{B} at an observer inclination $i = 70^\circ$.}
    \label{fig:Model_B_LPI_CPI_70_deg}
\end{figure*} 
\begin{figure*}[t]
    \centering
    \begin{subfigure}{0.44\textwidth}
        \centering
        \includegraphics[width=\textwidth]{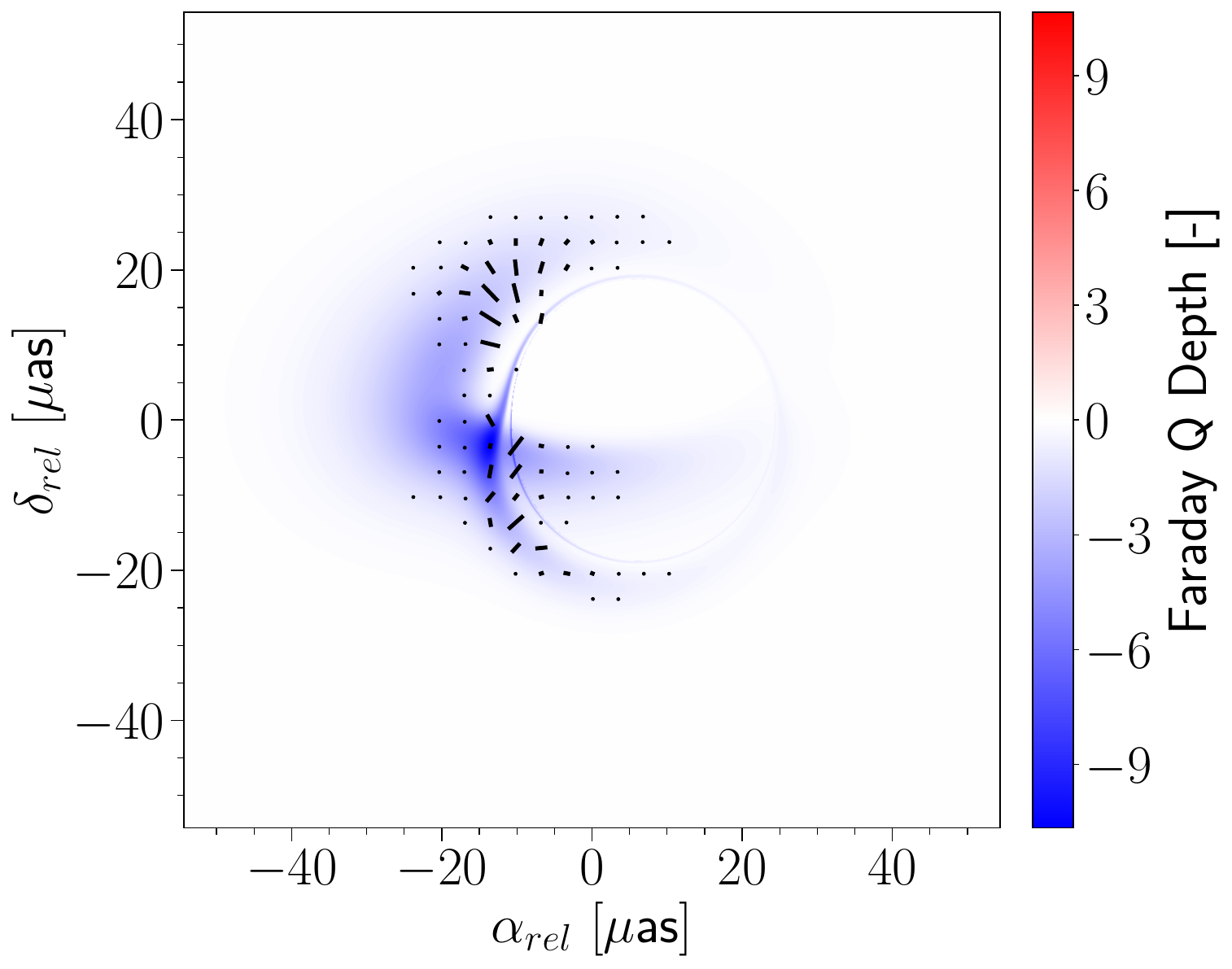}
    \end{subfigure}
    \begin{subfigure}{0.45\textwidth}
        \centering
        \includegraphics[width=\textwidth]{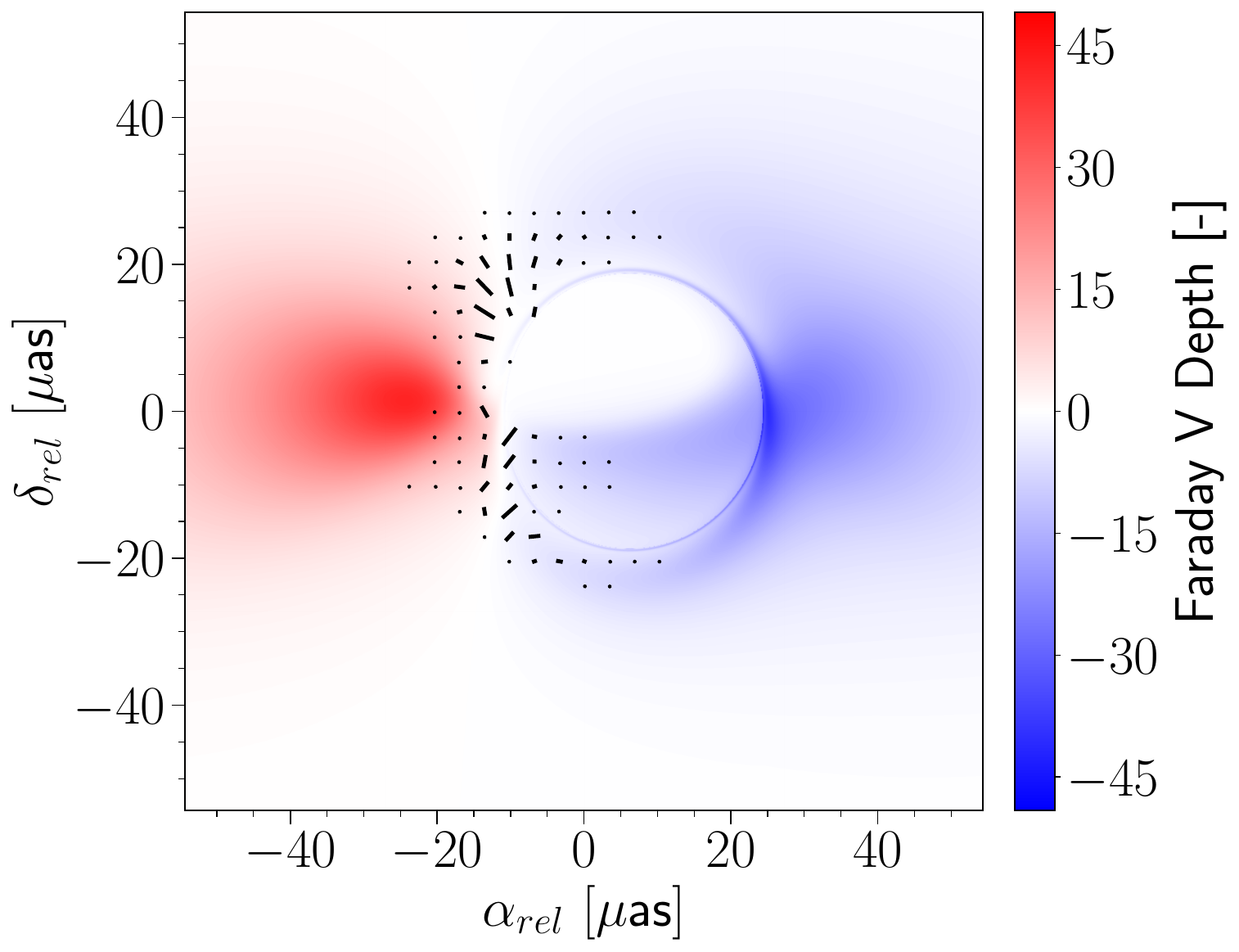}
    \end{subfigure}
    \caption{\small The Faraday depths $\tau_Q$ (left panel) and $\tau_V$ (right panel) for model \textbf{B} at an observer inclination $i = 70^\circ$.}
    \label{fig:Model_B_Faraday_depths_70_deg}
\end{figure*} 

Model \textbf{B} has a larger disk than both models \textbf{A} and \textbf{C}, and a higher central internal energy density $\epsilon_{\mathrm{c}}$. This makes the disk overall hotter, which necessitates a decrease in the central rest-mass density $\rho_{\mathrm{c}}$ in order to achieve a flux in the range $500 - 600$ mJy. Both of these effects contribute to a decrease in the Faraday rotation / conversion effects, and result in a significantly higher $m_\text{total}$. Even so, we still see a large proportion of circularly polarized radiation. This effect is common throughout most models we consider and is largely due to the ordered magnetic field structure. In particular, one can show that for emission media with low optical depths $\int_\gamma \alpha_\textbf{I} ds \ll 1$ and moderate to high Faraday depths $|\tau_U|\ge 1$, $|\tau_V|\ge 1$, the relative $\mathcal{Q}$ and $\mathcal{V}$ components of the radiation field approach a ratio, independent of the geodesic affine parameter $\lambda$ \cite{Dexter_2016} 
%
%
\begin{subequations}
    \begin{equation}
        \frac{\mathcal{Q}}{\mathcal{I}} \xrightarrow[\rho_Q\lambda\rightarrow\infty]{} \rho_\mathbf{Q}\frac{\mathcal{J}_\mathbf{Q}\rho_\mathbf{Q} + \mathcal{J}_\mathbf{V}\rho_\mathbf{V}}{\mathcal{J}_\textbf{I}(\rho_\mathbf{Q}^2 + \rho_\mathbf{V}^2)},
    \end{equation}
    \begin{equation}
        \frac{\mathcal{V}}{\mathcal{I}} \xrightarrow[\rho_V\lambda\rightarrow\infty]{} \rho_\mathbf{V}\frac{\mathcal{J}_\mathbf{Q}\rho_\mathbf{Q} + \mathcal{J}_\mathbf{V}\rho_\mathbf{V}}{\mathcal{J}_\textbf{I}(\rho_\mathbf{Q}^2 + \rho_\mathbf{V}^2)}.
    \end{equation}
\end{subequations}

\noindent From this it follows that the ratio between linear and circular polarization amounts tend towards the ratio of rotativity and conversion functions \cite{Akiyama_2023}
\begin{equation}
    \bigg|\frac{\mathcal{V}}{\mathcal{Q}}\bigg| \propto \bigg|\frac{\rho_\mathbf{V}}{\rho_\mathbf{Q}}\bigg|\rightarrow\frac{|\textbf{CP}_\text{I}|}{\textbf{LP}_\text{I}} \propto \bigg|\frac{\tau_\mathbf{V}}{\tau_\mathbf{Q}}\bigg|.
\end{equation}
\noindent We find that our models satisfy $|\tau_\mathbf{V}| \gtrapprox |\tau_\mathbf{Q}|$ (see figures \ref{fig:Model_A_Faraday_depths_17_deg}, \ref{fig:Model_B_Faraday_depths_70_deg}), which explains the large $\textbf{CP}_\text{I}$ fraction, compared to $\textbf{LP}_\text{I}$, in all of our simulations. Similar results were obtained when testing the polarized ray tracing codes presented in \cite{Aimar_2024}. In \cite{Akiyama_2023} it is demonstrated that phenomenological models with an ordered magnetic field can be made to produce a low $\textbf{CP}_\text{I}$ to $\textbf{LP}_\text{I}$ ratio by introducing a spatial twist to the projected magnetic field, which counteracts the effects of Faraday rotation.

\begin{figure*}[!t]
    \centering
    \begin{subfigure}{0.44\textwidth}
        \centering
        \includegraphics[width=\textwidth]{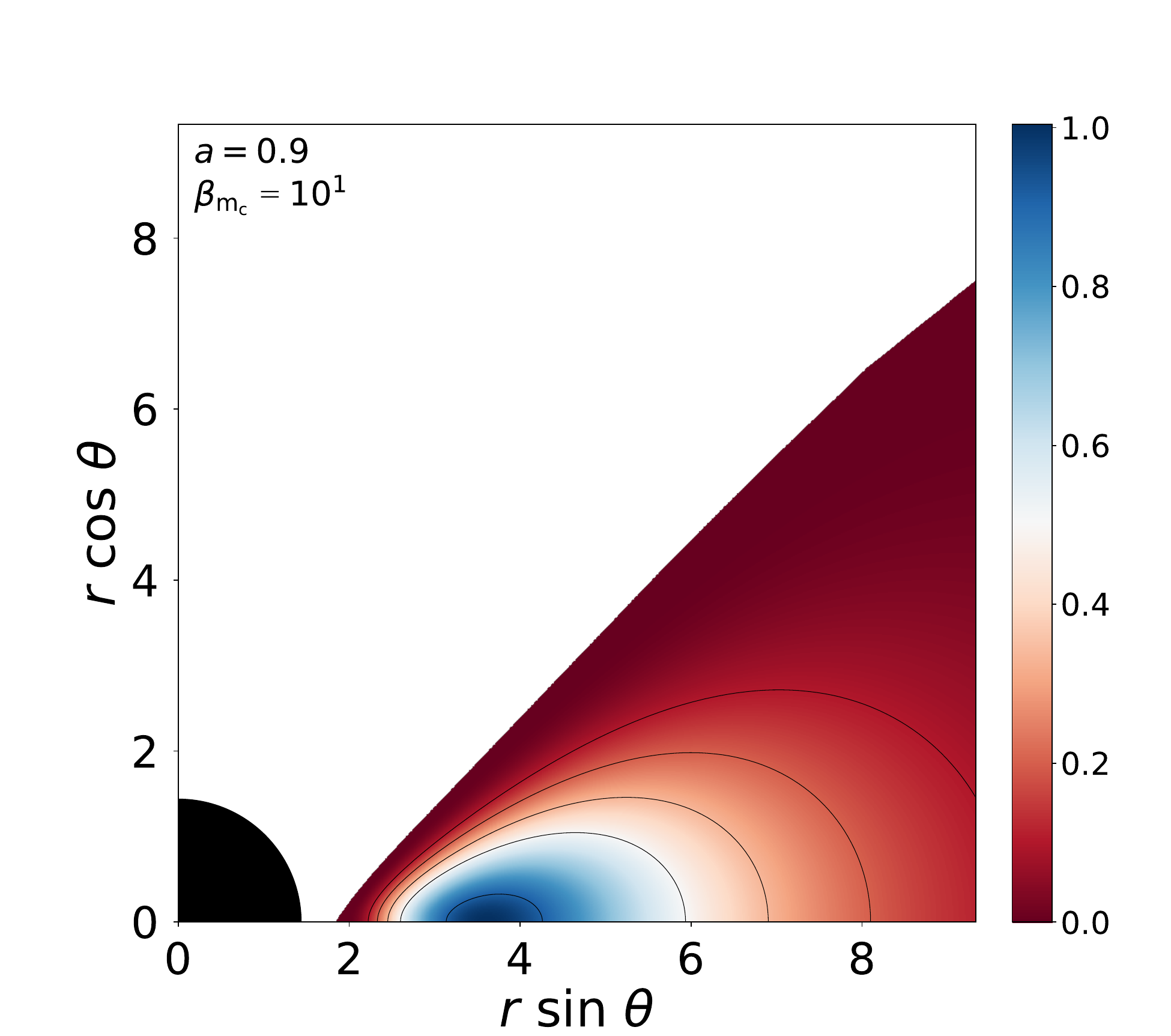}
    \end{subfigure}
    \begin{subfigure}{0.44\textwidth}
        \centering
        \includegraphics[width=\textwidth]{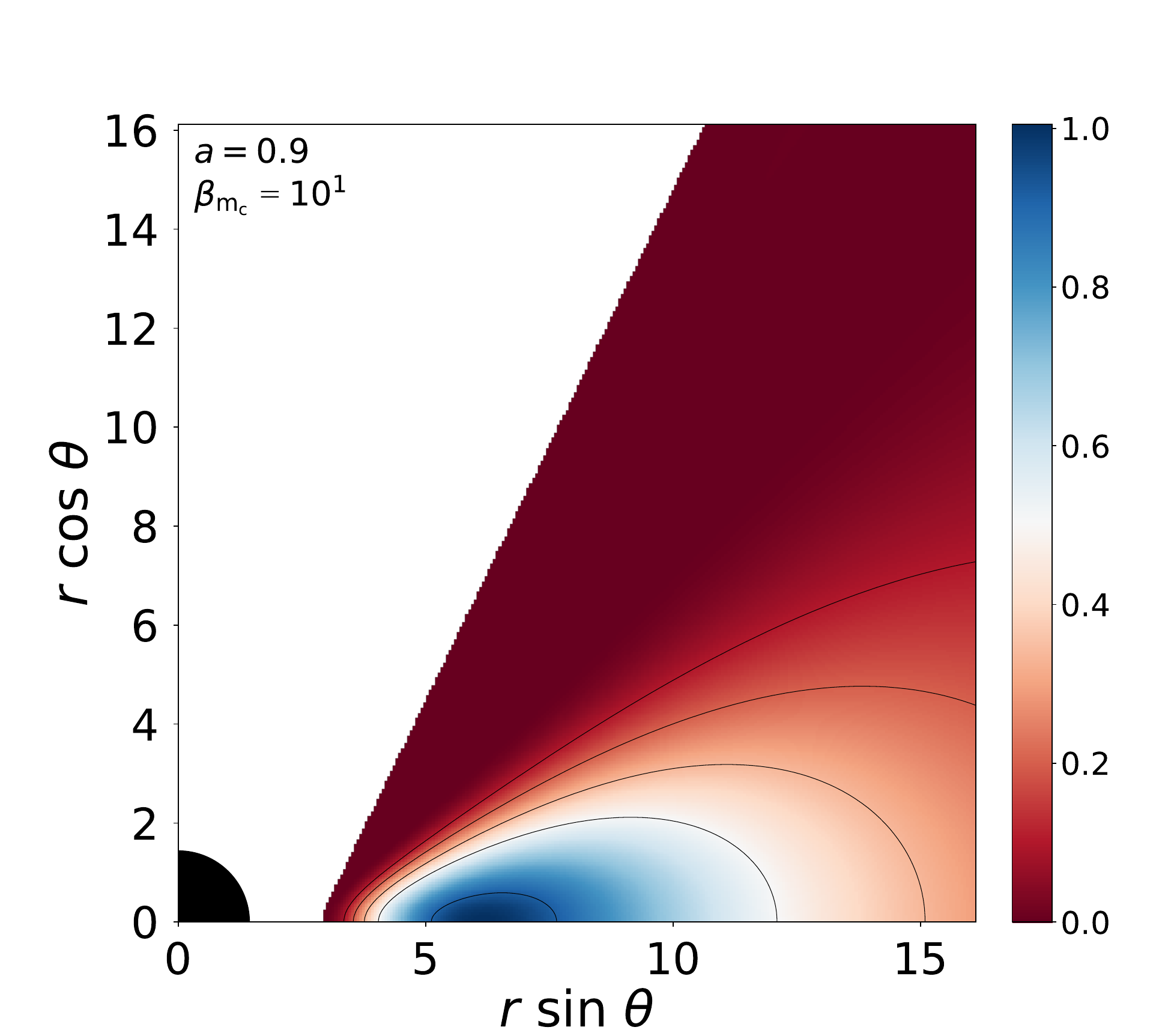}
    \end{subfigure}
    \caption{\small The meridional slice of model \textbf{D} (left panel) and model \textbf{E} (right panel). The colormap shows the rest-mass density variation with respect to the center.}
    \label{fig:Slices_Models_D_E}
\end{figure*} 

One further consequence of the ordered toroidal magnetic field in our models is that at low observer inclinations, the sign of the local dot product between the magnetic field and photon wave vector keeps approximately the same sign throughout the disk. This results in a coherent generation of circular polarization with the same handedness. At high inclinations, on the other hand, the emission medium is no longer symmetric along the line of sight to the observer, and we see the generation of left- and right-handed circular polarization. This effect has been observed for evolved models with a toroidally dominated magnetic field \cite{Akiyama_2023, Tsunetoe2021}. Our results at higher inclinations are qualitatively similar, and are presented on figures \ref{fig:Model_B_LPI_CPI_70_deg} and \ref{fig:Model_B_Faraday_depths_70_deg} for model \textbf{B} (as it most clearly demonstrates the effect).

We see that the circular polarization of the image now has a dipolar structure, which follows the sign of $\tau_\textbf{V}$. We see the formation of a vertical strip with $\tau_\textbf{V}\approx 0$ near the left edge of the black hole shadow, which is an effect also observed in \cite{Tsunetoe2021} for an evolved model. Near that strip we have moderately weak Faraday effects and thus recover a significant portion of the linear polarization. Away from that strip we have  $\big|\frac{\tau_\mathbf{V}}{\tau_\mathbf{Q}}\big| \gg 1$ and the image practically loses all linear polarization. These results are qualitatively similar across all models we consider.

\subsection{The role of the angular momentum profile}

\begin{figure}[t]
    \centering
    \begin{subfigure}{0.45\textwidth}
        \centering
        \includegraphics[width=\textwidth]{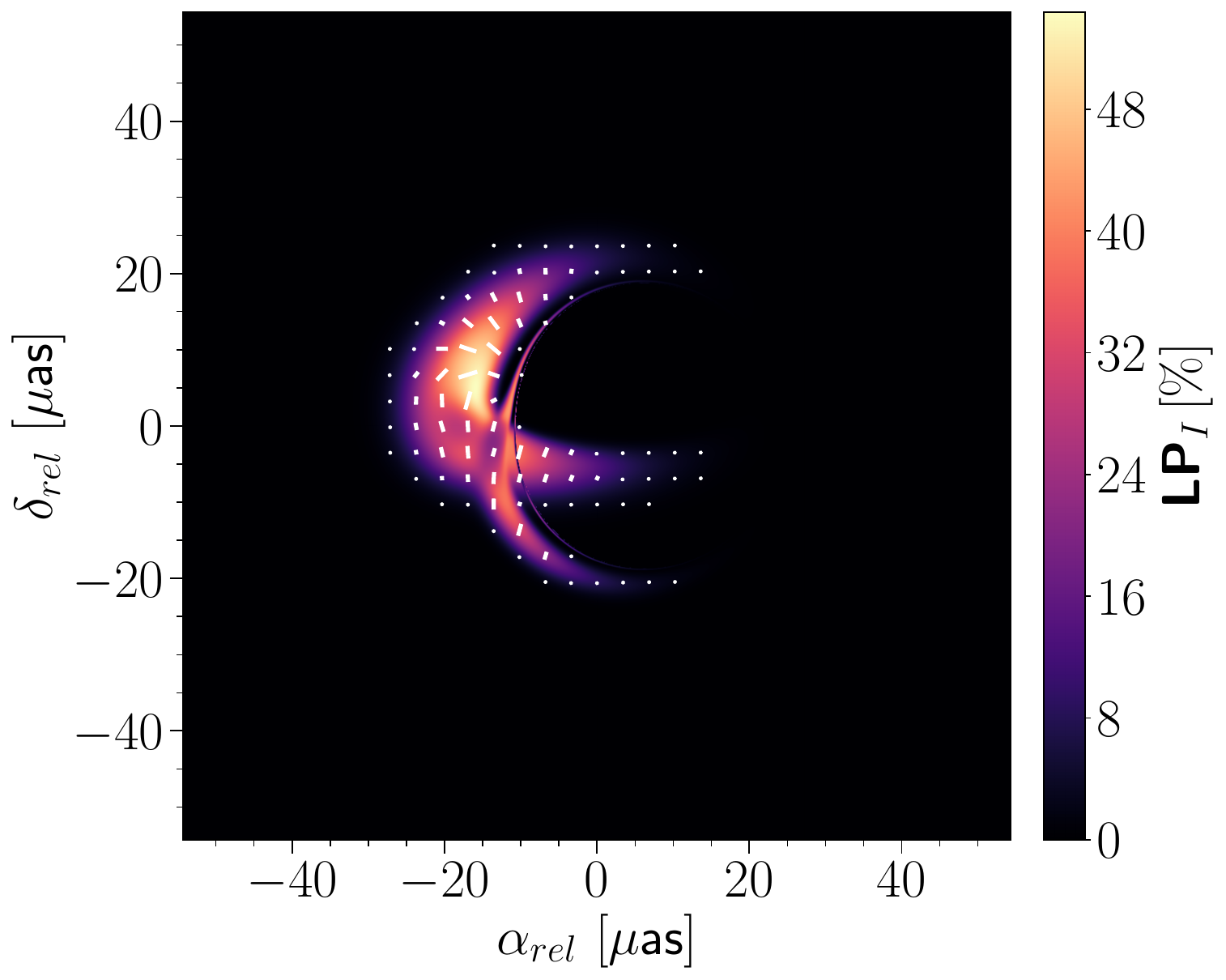}
    \end{subfigure}
    \caption{\small The linearly polarized fraction $\textbf{LP}_\text{I}$ of model \textbf{D} at an observer inclination of $i = 70^\circ$. The global image properties can be found in Table~\ref{tab_model_properties}.}
    \label{fig:LP_frac_model_D}
\end{figure}

In this section we explore the observational imprints of the angular momentum profile. For this purpose we consider models \textbf{D} and \textbf{E}, which differ from model \textbf{A} only in the angular momentum prescription. Model \textbf{D} has its exponent $\alpha$ reduced to 0.5, while model \textbf{E} has a value of $\ell_0 $ such that $\ell_0 / \ell^* > 1$. Figure \ref{fig:Slices_Models_D_E} shows the effects of these changes on the disk's density morphology. Comparing with figure \ref{fig:Model_A_Stokes_I}, we see that model \textbf{D}'s density profile is similar to that of \textbf{A}. The main effect of reducing the angular momentum exponent $\alpha$ is a substantial increase in the central internal energy density $\epsilon_{\mathrm{c}}$ (see Table \ref{tab_model_properties}). The intrinsic emissivity of the disk scales strongly with the temperature, which forces us to decrease the central rest-mass density of the model in order to get it into the $F_\nu\approx 500 - 600$ mJy range. As we saw in Eq.~\eqref{rho_density_scaling}, this has the observational effect of suppressing depolarization inside the disk. The result is a very high amount of linear polarization $m_\text{total}\approx 82.55\,\%$, and a low amount of circular polarization $\mathcal{V}_\text{total}\approx 5.239\,\%$ at low inclinations. At high inclinations the model retains most of its linear polarization with $m_\text{total}\approx 66.71\,\%$ (see Fig.~\ref{fig:LP_frac_model_D}) and produces only a modest amount of circular polarization $\mathcal{V}_\text{total}\approx 12.55\,\%$, which is predominantly right handed.

Model \textbf{E} on the other hand retains a very similar central energy density to model \textbf{A}, but the extent of the disk is much larger. A larger emitting region naturally leads to a higher observed flux in the optically thin regime. We must therefore decrease the central rest-mass density of this model as well. What is interesting to note however, is that due to the substantially higher $\epsilon_c$ of model \textbf{D}, it produces a higher observed flux than model \textbf{E} for a fixed $\rho_c$, even though the latter's disk extent is larger. The result is that model \textbf{E}'s central density is larger than that of model \textbf{D} in order to satisfy our flux constraint. This in turn results in model \textbf{E}'s image being more depolarized than that of model \textbf{D}.

\subsection{Simulated EHT observations}

In this section we construct the polarized image of model \textbf{A} under the realistic observational conditions of the \ac{EHT}. For this purpose we utilize the \texttt{ehtim} package \cite{Chael_2018}, which simulates radio interferometric observations of a given astrophysical source and reconstructs its intensity distribution on the observer's sky using a regularized maximum likelihood method.

We adapt model \textbf{A} to the galactic target M87* and use \texttt{ehtim} to generate a simulated 24 hour observation from the 2017 \ac{EHT} array. We set the integration time to 30 s and the scan advance time to 600 s. We then use this observation to reconstruct the polarized intensity distribution of the source.

The regularized maximum likelihood method that \texttt{ehtim} uses for image reconstruction defines an objective function $J(I)$, given by the following expression
\begin{equation}\label{ehtim_cost_f}
    J(I) = \sum_\text{Data terms}\alpha_D\chi^2_D(\bm{I},\bm{d}) - \sum_\text{Regularizers}\beta_R S_R(\bm{I}).
\end{equation}
\noindent The quantities $\chi^2_D(\bm{I},\bm{d})$ represent the log probability that the data $\bm{d}$ could be observed, given the underlying image $\bm{I}$, and are built from the complex visibilities $V_{ij}$, produced from the simulated observation\footnote{One defines the visibility $V_{ij}$ as the Fourier transform $\tilde{I}$ of the intensity distribution on the observer's sky $I$, corrupted by the noise and gain uncertainties of each receiving station. The visibilities are then computed as $V_{ij} = G_iG_je^{i(\phi_i - \phi_j)}\left(\tilde{I}+\epsilon_{ij}\right)$, where $G_je^{i\phi_j}$ are the complex gains of the j-th station and $\epsilon_{ij}$ is the thermal noise \cite{Chael_2018}.}. The functions $S_R(\bm{I})$ are regularizing functions, which serve to constrain the space of possible images, corresponding to the observed data $\bm{d}$. They are built directly from the intensity distribution of the image. The parameters $\{\alpha_D, \beta_R\}$ serve to control the relative weight of each term in Eq.~\eqref{ehtim_cost_f}. The reconstruction procedure is split into two steps. First we perform a completely unpolarized reconstruction (constraining only the Stokes $I$ parameter). We then use that result as a fixed background on which to constrain the polarization components $Q$ and $U$.

\begin{figure*}[!t]
    \centering
    \begin{subfigure}{0.33\textwidth}
        \centering
        \includegraphics[width=\textwidth]{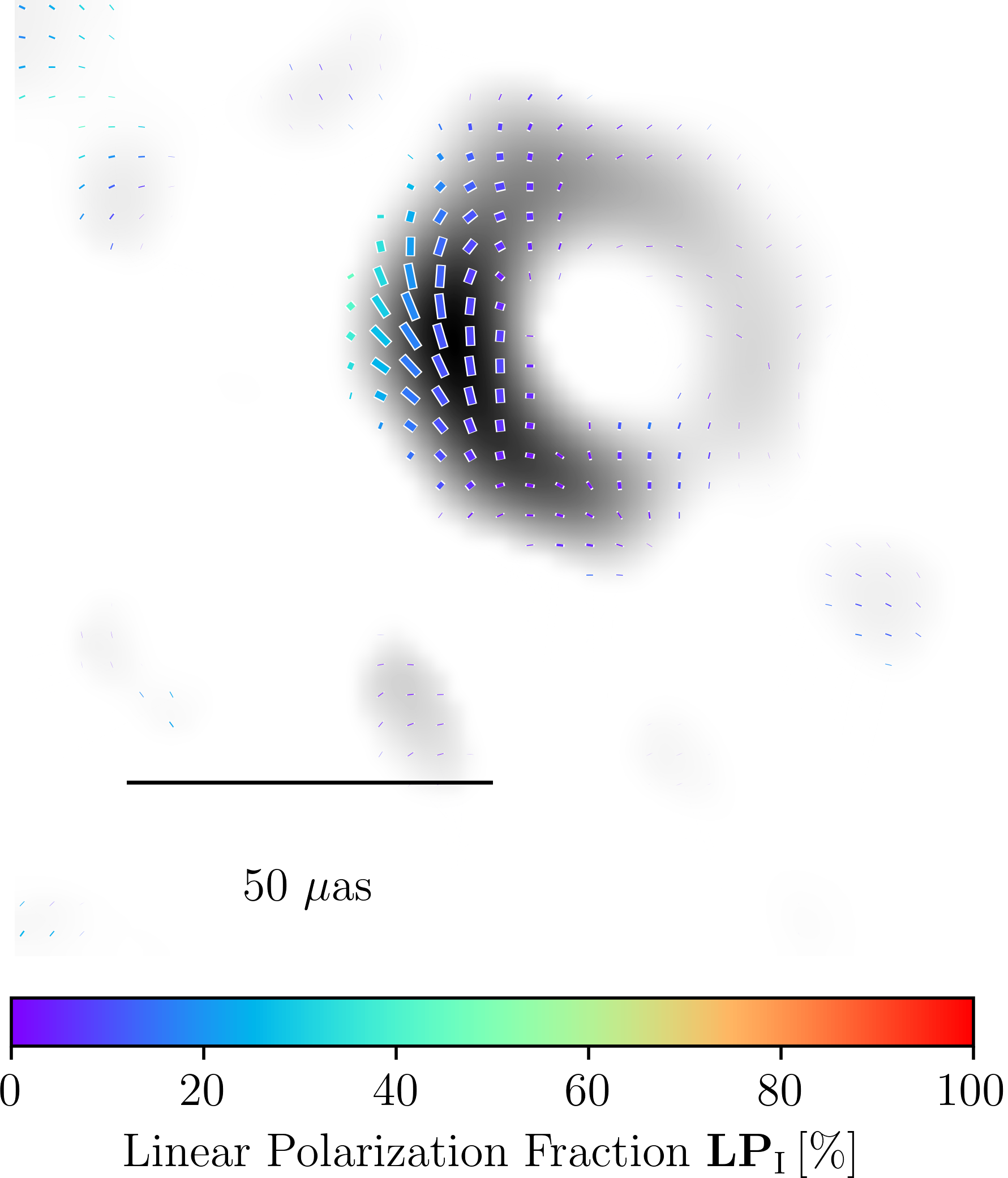}
    \end{subfigure}
    \begin{subfigure}{0.33\textwidth}
        \centering
        \includegraphics[width=\textwidth]{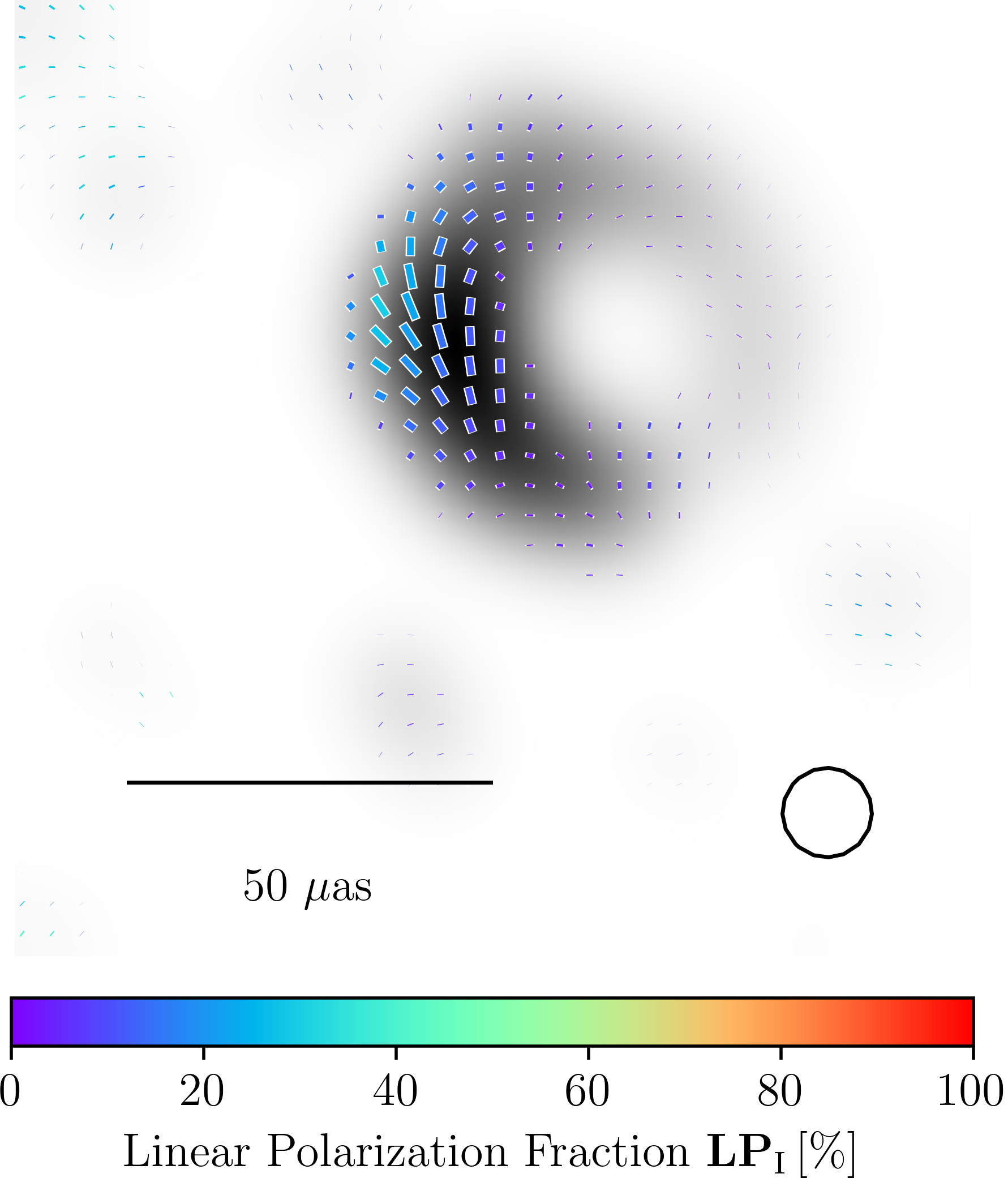}
    \end{subfigure}
    \begin{subfigure}{0.33\textwidth}
        \centering
        \includegraphics[width=\textwidth]{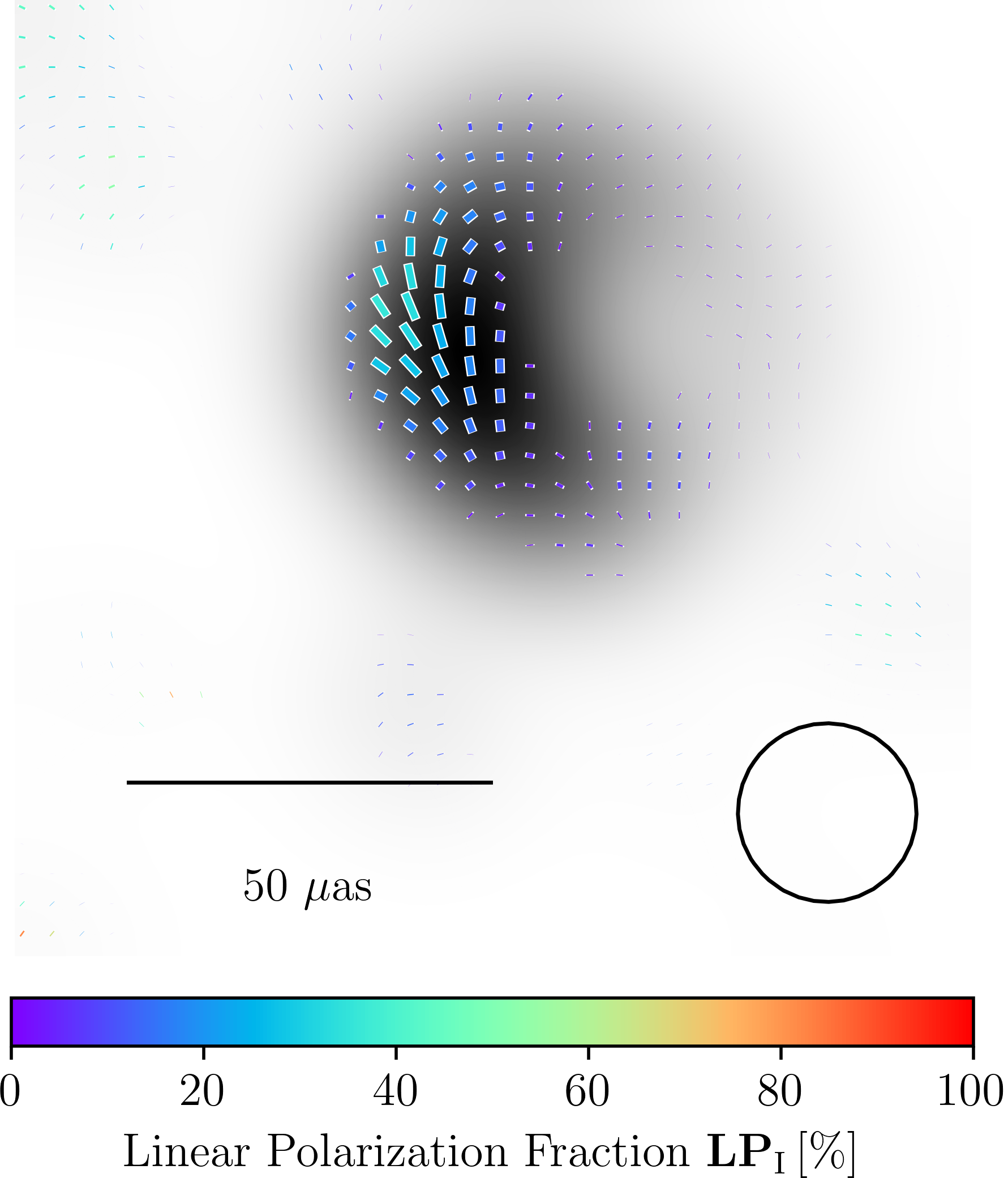}
    \end{subfigure}
    \caption{\small Reconstructed polarized images of model \textbf{A} at an observer inclination $i = 17^\circ$, using the 2017 \ac{EHT} array. The left panel show the raw output of the minimizer. The middle and right panels are blurred with to an effective resolution of $12\,\mu$arcsec and $24\,\mu$arcsec, respectively. All three reconstructions show $m_\text{total} \approx 8.597\, \%$ and $m_\text{net}\approx 3.257\,\%$.}
    \label{fig:Model_A_Polarized_Reconstructions}
\end{figure*} 

Our choice of data and regularization terms for the unpolarized step follows \cite{Chael_2018}. The data terms we choose correspond to visibility amplitudes $\chi^2_\text{amp}$, log closure amplitude $\chi^2_\text{cl amp}$, and closure phases $\chi^2_\text{cl phase}$. Their definitions are \cite{Chael_2016}
\begin{subequations}
   \begin{equation}
        \chi^2_\text{amp} = \frac{1}{N}\sum_{\langle ij \rangle}\frac{\left(|V_{ij}| - |V^\prime_{ij}|\right)^2}{\sigma_{ij}^2},
    \end{equation}
    \begin{equation}
        \chi^2_\text{log cl amp} = \frac{1}{N_C}\sum_{\langle ij \rangle}\frac{|V_{C,\,ij}|^2}{\sigma_{C,\,ij}^2}\left(\log\frac{ |V_{C,\, ij}|}{|V^\prime_{C,\, ij}|}\right)^2,
    \end{equation}
    \begin{equation}
        \chi^2_\text{cl phase} = \frac{1}{N_\psi}\sum_{\langle ij \rangle}\frac{|e^{i\psi_{ij}} - e^{i\psi^\prime_{ij}}|^2}{\sigma_{\psi,\,ij}^2},
    \end{equation}
\end{subequations}
\noindent where the summation over $ij$ is done only over those station pairs $ij$, which give independent data terms (the number of which is labeled as $N$). The quantities labeled with a prime denote those of the reconstructed image, while the ones without denote those from the simulated observation. The quantities $|V_{C,\,ij}|$ are the closure amplitudes, formed as the ratio of visibilities measured from four different stations, and $\psi_{ij}$ are the complex phases of the visibilities. Each term in the above sums has a corresponding measurement error $\sigma$, which is a function of the station parameters (an input to the simulation). For the polarized step of the reconstruction we use the polarized visibilities $\chi^2_\text{pvis}$ and linear polarization fraction $\chi^2_{m}$ \cite{Akiyama_2021}, defined as \cite{Chael_2016}
\begin{subequations}
   \begin{equation}
        \chi^2_\text{pvis} = \frac{1}{N_\text{pvis}}\sum_{\langle ij \rangle}\frac{\left(\tilde{P}_{ij} - \tilde{P}^\prime_{ij}\right)^2}{\sigma_{\text{pvis},\, ij}^2},\quad \tilde{P}_{ij} = \tilde{Q}_{\nu,\,ij} + i\tilde{U}_{\nu, ij} \, ,
    \end{equation}
    \begin{equation}
        \chi^2_{m} = \frac{1}{N_\text{m}}\sum_{\langle ij \rangle}\frac{\left(\tilde{m}_{ij} - \tilde{m}^\prime_{ij}\right)^2}{\sigma_{\text{m},ij}^2},\quad \tilde{m}_{ij} = \frac{\tilde{P}_{ij}}{\tilde{I}_{ij}},
    \end{equation}
\end{subequations}
\noindent where $\tilde{Q}$ and $\tilde{U}$ are the Fourier transforms of the linearly polarized Stokes components of the image. The regularizer terms we use for the unpolarized reconstruction step are the image "entropy" $S_\text{entropy}$, the isotropic total squared variation regularizer (TVS) $S_\text{TVS}$, the total flux regularizer $S_\text{flux}$, and centroid regularizer $S_\text{cm}$. Their definitions are the following
\begin{subequations}
    \begin{equation}
        S_\text{entropy} = -\sum_i I_i^\prime\log\left(\frac{I_i^\prime}{P_i^\prime}\right),
    \end{equation}
    \begin{equation}
        S_\text{TVS} = -\sum_{ij}\left[\left(I_{i + 1,j}^\prime-I_{ij}^\prime\right)^2 +\left(I_{i,j+1}^\prime-I_{ij}^\prime\right)^2 \right],
    \end{equation}
    \begin{equation}
        S_\text{flux} = - \left(\sum_iI_i^\prime - F_\nu\right)^2,
    \end{equation}
    \begin{equation}
        S_\text{cm} = -\left(\sum_iI_i^\prime x_i^\prime - F_\nu\delta_x\right)^2 -\left(\sum_iI_i^\prime y_i^\prime - F_\nu\delta_y\right)^2,
    \end{equation}
\end{subequations}

\begin{table*}[t]
    \caption{\small Parameter values used in the unpolarized step of the reconstructions, presented on figure \ref{fig:Model_A_Polarized_Reconstructions}. \label{tab:ehtim_params} }
      \centering
  \footnotesize
    \setlength{\tabcolsep}{7.7pt} 
    \renewcommand{\arraystretch}{1.4} 
    \vspace{0.0mm} 
  \begin{tabular}{|c|cccccccc|}
    \hline
    Stage & $\alpha_\text{amp}$ & $\alpha_\text{log cl amp}$ & $\alpha_\text{cl phase}$ & $\beta_\text{entropy}$ & $\beta_\text{TVS}$ & $\beta_\text{Flux}$ & $\beta_\text{cm}$ & $N_\text{iter}$ \\
    \hline\hline
    $\mathbf{I}$ & 100 & 100 & 200 & 1 & 1 & 100 & 100 & 100\\ 
    \hline
    $\mathbf{II}$  & 100 & 100 & 75 & 1 & 50 & 50 & 50 & 300\\ 
    \hline
    $\mathbf{III}$ & 10 & 100 & 50 & 1 & 100 & 10 & 10 & 400\\ 
    \hline
    $\mathbf{IV}$  & 1 & 100 & 100 & 1 & 500 & 1 & 1 & 400\\   
    \hline \hline
    \end{tabular}   
\end{table*}

\noindent where $\{\delta_x, \delta_y\}$ are the coordinates of the desired image centroid. The entropy regularizer rewards pixel-to-pixel similarity to a "prior" image $P$. In practice the reconstruction procedure is carried out in stages, starting from an initial "seed" image (in our case a Gaussian). This is taken as the initial "prior" image, after which the output of each reconstruction stage is taken as the "prior" image for the next. 

For the polarized reconstruction step, we adopt the Holdaway - Wardle entropy $S_\text{HW}$, and the polarized isotropic total variation $S_\text{pTV}$ \cite{Chael_2016}. The parameter $m_\text{max}$ in Eq.~\eqref{S_HW_def} corresponds to the maximum allowed linear polarization fraction of the reconstructed image. We adopt the default \texttt{ehtim} value of $m_\text{max} = 1$. In Eq.~\eqref{pTV_def}, the polarized Stokes components $Q_\nu$ and $U_\nu$ are in the image domain (not the Fourier domain). Finally, the number of imaging stages and weight values are adapted from \cite{Chael_2016, Chael_2018} and presented in Tables \ref{tab:ehtim_params} and \ref{tab:ehtim_params_pol}. We also include both gain errors with a $10\%$ fractional standard deviation, and phase errors with a $10^\circ$ standard deviation into the simulated observation.

For the polarized reconstruction step we use a total of 75 imaging stages, with D-term calibrations every 3 stages. Regularized maximum likelihood methods can exhibit "super-resolution" effects, where they produce structures smaller than the effective resolution of the telescope array would allow. For this reason, the output of every imaging stage gets convolved with a Gaussian, whose FWHM is proportional to the effective array resolution, before being fed back into the imaging pipeline.
\begin{widetext}
    \begin{subequations}
        \begin{equation}\label{S_HW_def}
            S_\text{HW} = -\sum_i I^\prime_i\left[\frac{m_\text{max} + m^\prime_i}{2}\log\left(\frac{m_\text{max} + m^\prime_i}{2}\right) + \frac{m_\text{max} - m^\prime_i}{2}\log\left(\frac{m_\text{max} - m^\prime_i}{2}\right)\right]
        \end{equation}
        \begin{equation}\label{pTV_def}
            S_\text{pTV} = -\sum_{ij}\left[\left(P_{i + 1,j}-P_{ij}\right)^2 +\left(P_{i,j+1}-P_{ij}\right)^2 \right]^{1/2}, \quad P_{ij} = Q_{\nu,\,ij} + iU_{\nu, ij}.
        \end{equation}
    \end{subequations}
\end{widetext}

\begin{table}[h]
  \caption{\small Parameter values used in the polarized step of the reconstructions, presented on figure \ref{fig:Model_A_Polarized_Reconstructions}. In the final column, $n$ is the current stage number. The values of the above parameters remain constant throughout the whole polarized reconstruction step.\label{tab:ehtim_params_pol} }
  \centering
  \footnotesize
    \setlength{\tabcolsep}{7.7pt} 
    \renewcommand{\arraystretch}{1.4} 
    \vspace{0.0mm} 
  \begin{tabular}{|ccccc|}
    \hline
    $\alpha_\text{m}$ & $\alpha_\text{pvis}$ & $\beta_\text{ptv}$ & $\beta_\text{HW}$ & $N_\text{iter}$  \\
    \hline
     1 & 1 & 1 & 100 & $200 + 50n$\\ 
     \hline\hline
    \end{tabular}   
\end{table}

Our reconstructions of model \textbf{A} at a 17 degree inclination is presented on figure \ref{fig:Model_A_Polarized_Reconstructions}. The left panel shows the final output of the reconstruction procedure, convolved with one half the nominal array resolution $\approx 12\,\mu\text{arcsec}$, while the right panel shows a convolution with the full array resolution $\approx 24\,\mu\text{arcsec}$.

To analyze the image morphology, we employ the \texttt{VIDA} package \cite{Tiede_2022}, which fits analytical templates to a given input image. The best fit template's geometrical properties are then interpreted as characterizing the image itself. We choose this template to be an ellipse with a Gaussian thickness, overplayed with a asymmetric ring. The analytical expression for this template is
\begin{equation}
	S(x,y;\theta) = N_0\left[1 + s\cos(\phi - \xi_s)\right]e^{-\frac{d_\theta^2(x,y)}{2\sigma^2}}.
\end{equation}
The index $\theta$ is the set of geometric parameters of the ellipse $\theta = \{d_0,\tau,\xi_e,x_0,y_0\}$, with $d_0 = 2\sqrt{ab}$, $\tau = 1-\frac{b}{a}$, $\xi_e$ is the orientation angle of the ellipse and $\{x_0,y_0\}$ denotes its center. The quantity $d_\theta(x,y)$ denotes the minimum distance from the point $\{x,y\}$ to a point on the ellipse, while the parameters $\{s,\xi_s\}$ control the strength and orientation of the asymmetric ring, respectively. Finally $N_0$ is a normalization constant, introduced for numerical convenience and $\sigma$ controls the thickness of the template. We fit this template to the unblurred reconstruction (left-most panel of figure \ref{fig:Model_A_Polarized_Reconstructions}), and give the its parameters in Table \ref{tab_reconstruction_properties}. 

We find that our reconstruction's angular diameter $d_0$ is in good agreement with the M87* data from 2017 \cite{EHTCIV}. The Gaussian width $\sigma$ on the other hand is slightly below the lower bounds, given in \cite{EHTCIV} (note that they use the image FWHM $w$, which is connected to our $\sigma$ via $w = 2\sqrt{2\ln 2}\sigma$). We also find comparable global polarization fractions $m_\text{tot} \approx 8.597\,\%$ and $m_\text{net}\approx3.257\,\%$ to those reported in \cite{EHTCVIII}.

\begin{table}[t]
  \caption{\small Geometric properties of the reconstructed images, presented on figure \ref{fig:Model_A_Polarized_Reconstructions}. \label{tab_reconstruction_properties}} 
  \centering
  \footnotesize
    \setlength{\tabcolsep}{7.7pt} 
    \renewcommand{\arraystretch}{1.4} 
    \vspace{0.0mm} 
\begin{tabular}{|cccc|}
	\hline
	$d_0$ [$\mu$as] & $\sigma$ [$\mu$as] & $\tau$ [-] & $\xi_e$ [-] \\
	\hline
	41.25 & 5.479 & 0.047 & 0.893 \\
    \hline\hline
    $x_0$ [$\mu$as] & $y_0$ [$\mu$as] & $s$ [-] & $\xi_s$ [-] \\
	\hline
    -14.06 & 20.17 & 0.824 & -0.021 \\
	\hline\hline
\end{tabular}  
\end{table}

\section{Discussion and conclusion}\label{sec:conclusions}

We have studied the observational signatures of self-consistent magnetized thick tori in hydrostatic equilibrium around Kerr black holes, with a physically motivated non-constant angular momentum distribution, and assessed their ability to reproduce the key observational features of M87$^*$ as measured by the EHT. These models retain the self-consistent relativistic structure and kinematics that purely phenomenological disk models lack, at a computational cost that allows the systematic parameter surveys that \ac{GRMHD} simulations cannot afford. Our approach allows one to tie the observational signature of the disk to its physical characteristics. In particular, we have found that the polarized component of the radiation field emitted from the disk is dominated by Faraday effects at 230 GHz.

To qualitatively reproduce the linearly polarized signature of M87*, our models favor a high spin black hole, surrounded by a weakly magnetized accretion disk $\beta_{\mathrm{m,c}} = 10$, possessing an angular momentum profile such that $\ell_0 / \ell_\text{mb} < 1$ and a comparatively small vertical extent. We find that flattening out the angular momentum profile (decreasing $\alpha$) has the effect of increasing the characteristic disk temperature (derived from the central internal energy density $\epsilon_{\mathrm{c}}$), which counteracts Faraday effects and leads to a higher global polarization fraction $m_\text{tot}$. Alternatively, increasing $\ell_0$ moves the central regions of the disk further out, while only weakly affecting the characteristic temperature. This makes its active region larger, increasing the observed flux and the apparent size of the image. Furthermore, we find that increasing the potential gap $\Delta W$ of the disk increases its vertical extent and characteristic temperature.

Therefore, reproducing a given polarization signature using our models requires balancing the depolarizing Faraday effects with the overall emission and absorption strength. All three depend strongly on the disk rest-mass density, magnetic field and temperature, and our models prescribe polytropic \ac{EOS} for the latter two. This means that we can directly tie the strength of the depolarizing Faraday effects to the disk density profile. For our chosen polytropic index $\Gamma = q = 4/3$, Faraday effects increase with density. Indeed, we find that the models which retain the highest degree of linear polarization are the ones with the smallest central rest-mass density $\rho_{\mathrm{c}}$.

In order to facilitate comparisons between our various disk models, we tuned the central rest-mass density of each model such that the observed flux $F_\nu$ lies in the range 500 -- 600 mJy. With this additional constraint, models with a larger disk extent require a lower $\rho_{\mathrm{c}}$ and thus tend to be more linearly polarized. On the other hand, smaller disks require a larger $\rho_{\mathrm{c}}$ in order to reach the imposed flux constraint, which renders them less linearly polarized. In this regard, our models' observational signatures exhibit a certain level of degeneracy with respect to the model properties. This is to be expected, given the task of constraining the large amount of parameters describing the disk structure (particularly the density, temperature, velocity and magnetic field profiles) with a small amount of observables (the total flux, image morphology and polarization pattern). Similar modeling challenges also occur with \ac{GRMHD} models, as commented in \cite{EHTCV, EHTCVIII}, and are inherent to this type of analysis.

Another general feature of our models is that when the rest-mass density is high enough to trigger significant Faraday effects, they tend to generate a large degree of circular polarization. At low inclinations it is predominantly left--handed, while at high inclinations the image displays a dipolar structure. We attribute this to the relative orientation between the emission direction and the toroidal magnetic field. At low inclinations the two are very nearly orthogonal, while at high inclinations they transition from anti-parallel to orthogonal to parallel when scanning horizontally across the image. This effect is expected for ordered toroidal magnetic fields and indicates that in order to reproduce the low amount of circular polarization observed for M87*, one must introduce a more complicated magnetic field geometry, which suppresses Faraday rotation \cite{EHT_IX}.

We end with a few words about one of the most notable differences between our equilibrium models and the GRMHD-based models of the EHT Collaboration, namely the morphology of the magnetic field. In our models the field is purely toroidal, as required by the self-consistent magnetized equilibrium construction of~\cite{Komissarov:2006nz}, whereas the GRMHD simulations preferred by the EHT Collaboration are initialized with a poloidal field that, in the MAD regime favored by the EHT data, retains a significant large-scale poloidal component threading the near-horizon region~\cite{EHTCV}. This difference has direct observational consequences. As mentioned above, the ordered toroidal geometry drives strong Faraday rotation and conversion, producing  substantial circular polarization fractions, and projects onto the observer's sky as a nearly azimuthal pattern at the low inclination of M87$^*$, broadly consistent with the coherent EVPA structure reported by the EHT Collaboration~\cite{Akiyama_2021}. At the same time, a purely toroidal field cannot sustain a Blandford-Znajek jet~\cite{Blandford:1977}. Hence, our models describe disk emission only and do not capture any jet contribution to the observed flux. We note, however, that SANE GRMHD models also develop a predominantly toroidal field in the bulk of the disk, so the comparison remains meaningful for the disk emission component. Moreover, precisely because the field topology differs from that of MAD models, any agreement with EHT observables is non-trivial: it allows one to identify which image features, in particular the ring diameter and brightness asymmetry, are robust to the magnetic field geometry, and which ones, such as the detailed polarization morphology and Faraday depth distribution, are sensitive to it. The self-consistent inclusion of a poloidal field component in equilibrium thick disk models remains an open problem and a natural direction for future work.

\acknowledgements

This work is supported by the Spanish Agencia Estatal de Investigaci\'on (grant PID2024-159689NB-C21) funded by MICIU/AEI/10.13039/501100011033 and by FEDER/EU, by the Generalitat Valenciana (Prometeo Excellence Programme grant CIPROM/2022/49), and by the European Horizon Europe staff exchange programme HORIZON-MSCA2021-SE-01 (grant NewFunFiCO-101086251). V.D., G.G.~and S.Y.~gratefully acknowledge the financial support of the Bulgarian National Science Fund (NSF) under Grant KP-06-DV/8 within the funding programme "VIHREN-2024". The numerical simulation was performed on Marenostrum 5 at the Barcelona Supercomputing Center, through the computer resources granted under 
AECT-2026-1-0040, and we thank the BSC staff for their technical support.
Claude models by Anthropic were used to draft portions of Section I from outlines prepared by the authors. No scientific results, analysis, or references were generated by the tool. All text was reviewed, verified, and edited by the authors, who take full responsibility for the content.

\newpage

\begin{appendix}

\onecolumngrid

\section{Physical properties of the disk models}\label{Appendix Models}

Table~\ref{tab_model_properties} provides a detailed description of the physical properties of the models considered in this paper. The quantities reported in the table are as follows: $\rho_{\mathrm{c}}$ is the central mass density, $\epsilon_{\mathrm{c}}$ is the central internal energy density, $p_{\mathrm{c}}$ in the central gas pressure, $r_{\mathrm{c}}$ is the equatorial distance to the disk center, $\alpha$ is the angular momentum exponent in Eq.~\eqref{ell_profile}, $\Delta W$ is the gravitational potential difference between the center and the inner radius of the disk, $\ell_0 / \ell^*$ is the ratio of the angular momentum constant $\ell_0$ and the value angular momentum that yields $W_{\mathrm{cusp}} = 0$ for a particular value of $\alpha$,  $\ell^*$,  and $a_{\mathrm{BH}}$ is the central black hole spin parameter. See also~\cite{GimenoFont:2017} for further details.

\begin{table*}[htbp]
  \caption{\small Physical properties of the five representative accretion disk models considered in the main text, as well as eight supplementary ones. Each model has a magnetization parameter $\beta_{\mathrm{m,c}} = 10$. \label{tab_model_properties}}
  \centering
  \footnotesize
    \setlength{\tabcolsep}{7.7pt} 
    \renewcommand{\arraystretch}{1.4} 
    \vspace{0.0mm} 
  \begin{tabular}{|c|cccccccc|}
    \hline
    Model & $\rho_{\mathrm{c}}$ & $\epsilon_{\mathrm{c}}$ & $p_{\mathrm{c}}$ & $r_{\mathrm{c}}\,$ & $\alpha\,$ & $\Delta W$ & $\ell_0 / \ell^*$ & $a_{\mathrm{BH}}$ \\
    \hline
    \hline
    $\mathbf{A}$ & $8.84\times 10^{-17}$ &  $1.978\times 10^{-2}$  & $5.828\times10^{-19}$ & $4.000$ & $0.75$ & $0.7$ & 0.995 & 0.9\\
    $\mathbf{B}$ & $4.16\times 10^{-17}$ &  $2.409\times 10^{-2}$ &  $3.340\times10^{-19}$ & $4.178$ & $0.75$ & $0.85$ & 0.997 & 0.9\\
    $\mathbf{C}$ & $2.29\times 10^{-16}$ &  $1.549\times 10^{-2}$ & $1.181\times10^{-18}$ & $3.808$ & $0.75$ & $0.55$ & 0.992 & 0.9\\
    $\mathbf{D}$ & $2.18\times 10^{-17}$& $3.698\times 10^{-2}$ & $2.692\times10^{-19}$ & 3.732 & 0.5 & 0.7 & 0.992 & 0.9 \\ 
    $\mathbf{E}$ & $3.07\times 10^{-17}$& $1.978\times 10^{-2}$ & $2.023\times10^{-19}$ & 6.447 & 0.75 & 0.7 & 1.030 & 0.9 \\
    \hline
    $\mathbf{S_1}$ & $3.38\times10^{-16}$ & $1.288\times 10^{-2}$ & $1.451\times10^{-19}$ & 6.912 & 0.5 & 0.5 & 0.982 & 0.5  \\ 
    $\mathbf{S_2}$  & $3.22\times 10^{-17}$ & $1.288\times 10^{-2}$ & $1.384\times10^{-19}$ & 17.07 & 0.5 & 0.5 & 1.142 & 0.5 \\ 
    $\mathbf{S_3}$ & $1.56\times 10^{-17}$& $2.335\times 10^{-2}$ & $1.214\times10^{-19}$ & 7.781 & 0.5 & 0.9 & 0.997 & 0.5 \ \\ 
    $\mathbf{S_4}$ & $1.17\times 10^{-17}$& $2.335\times 10^{-2}$ & $9.108\times10^{-20}$ & 9.016 & 0.5 & 0.9 & 1.018 & 0.5 \\ 
    $\mathbf{S_5}$ & $7.28\times 10^{-17}$& $2.621\times 10^{-2}$ & $6.361\times10^{-19}$ & 3.533 & 0.5 & 0.5 & 0.986 & 0.9 \\ 
    $\mathbf{S_6}$ & $9.62\times 10^{-18}$& $2.621\times 10^{-2}$ & $8.406\times10^{-20}$ & 8.413 & 0.5 & 0.5 & 1.124 & 0.9 \\ 
    $\mathbf{S_7}$ & $8.84\times 10^{-18}$ & $4.790\times 10^{-2}$ & $1.412\times10^{-19}$ & 3.905 & 0.5 & 0.9 & 0.998 & 0.9  \\ 
    $\mathbf{S_8}$ & $5.98\times 10^{-18}$ & $4.790\times 10^{-2}$ & $9.549\times10^{-20}$ & 4.489 & 0.5 & 0.9 & 1.016 & 0.9   \\  
    \hline\hline
  \end{tabular}   
\end{table*}

\section{Global properties of the simulated images}

Tables~\ref{tab:image_properties} and \ref{tab:image_properties_supplementary} report the global properties of the simulated images of the representative models and of the supplementary models, respectively. From left to right the columns report the total linear polarization fraction $m_\text{tot}$, the net linear polarization fraction $m_\text{net}$, the total circular polarization fraction $\mathcal{V}_\text{tot}$, the net circular polarization fraction $\mathcal{V}_\text{net}$, the total image flux $F_\nu$ and the observer inclination $i_\text{obs}$.

\begin{table*}[htbp]
 \caption{\small Global properties of the representative models' simulated images.\label{tab:image_properties} } 
  \centering
  \footnotesize
    \setlength{\tabcolsep}{7.7pt} 
    \renewcommand{\arraystretch}{1.4} 
    \vspace{0.0mm} 
  \begin{tabular}{|c|cccccc|}
    \hline
    Model & $m_\text{tot}\,[\%]$ & $m_\text{net}\,[\%]$ & $\mathcal{V}_\text{tot}\,[\%]$ & $\mathcal{V}_\text{net}\,[\%]$ & $F_\nu$ [mJy] & $i_\text{obs}\, [\text{deg]}$  \\
    \hline\hline
    \multirow{2}{*}{$\mathbf{A}$} & 13.06 & 0.035 & 27.24 & -27.24 & 560.2 & 17 \\ 
                                  & 10.56 & 0.014 & 15.13 & 1.226 & 880.0 & 70 \\
    \hline
    \multirow{2}{*}{$\mathbf{B}$}  & 64.93 & 0.157 & 20.35 & -20.35 & 562.7 & 17 \\   
                                   & 25.69 & 0.039 & 19.11 & 7.406 & 908.2 & 70 \\
    \hline
    \multirow{2}{*}{$\mathbf{C}$}  & 0.671 & 0.002 & 13.49 & -13.49 & 551.9 & 17 \\ 
                                   & 3.815 & 0.008 & 8.531 & -1.365 & 738.6 & 70 \\
    \hline
    \multirow{2}{*}{$\mathbf{D}$}  & 82.55 & 0.060 & 5.239 & -5.239 & 572.3 & 17 \\ 
                                   & 66.71 & 0.319 & 12.55 & 9.145 & 956.3 & 70 \\
    \hline
    \multirow{2}{*}{$\mathbf{E}$}  & 64.90 & 0.278 & 19.59 & -19.59 & 590.1 & 17 \\ 
                                   & 22.22 & 0.041 & 19.09 & 5.957 & 680.5 & 70 \\
    \hline \hline
    \end{tabular}  
\end{table*}

\begin{table*}[htbp]
  \caption{\small Global properties of the supplementary models' simulated images.    \label{tab:image_properties_supplementary} }
  \centering
  \footnotesize
    \setlength{\tabcolsep}{7.7pt} 
    \renewcommand{\arraystretch}{1.4} 
    \vspace{1.5mm} 
  \begin{tabular}{|c|cccccc|}    
    \hline
    Model & $m_\text{tot}\,[\%]$ & $m_\text{net}\,[\%]$ & $\mathcal{V}_\text{tot}\,[\%]$ & $\mathcal{V}_\text{net}\,[\%]$ & $F_\nu$ [mJy] & $i_\text{obs}\, [\text{deg]}$  \\
    \hline\hline
    \multirow{2}{*}{$\mathbf{S_1}$}  & 1.549 & 0.010 & 18.57 & -18.57 & 567.8 & 17 \\
                                     & 3.999 & 0.016 & 12.91 & 2.174 & 686.4 & 70 \\   
    \hline
    \multirow{2}{*}{$\mathbf{S_2}$}  & 23.40 & 0.043 & 25.06 & 0.216 & 557.6 & 17 \\
                                     & 6.291 & 0.019 & 14.09 & 1.717 & 352.6 & 70 \\    
    \hline
    \multirow{2}{*}{$\mathbf{S_3}$} & 84.19 & 0.184 & 7.409 & -7.409 & 558.4 & 17 \\ 
                                    & 47.50 & 0.054 & 18.69 & 11.08 & 598.4 & 70 \\
                                     
    \hline
    \multirow{2}{*}{$\mathbf{S_4}$}  & 86.43 & 0.170 & 4.853 & -4.850 & 543.2 & 17 \\
                                     & 59.03 & 0.073 & 16.40 & 10.03 & 499.1 & 70 \\
    \hline
    \multirow{2}{*}{$\mathbf{S_5}$}  & 42.87 & 0.089 & 27.60 & -27.60 & 559.5 & 17 \\
                                     & 20.39 & 0.062 & 14.12 & 0.808 & 894.0 & 70 \\
    \hline
    \multirow{2}{*}{$\mathbf{S_6}$}  & 87.73 & 0.105 & 2.963 & -2.963 & 587.0 & 17 \\
                                     & 76.23 & 0.284 & 12.35 & 8.294 & 544.1 & 70 \\
    \hline
    \multirow{2}{*}{$\mathbf{S_7}$}  & 85.45 & 0.036 & 1.094 & -1.090 & 592.5 & 17 \\
                                     & 73.89 & 0.331 & 4.635 & -3.521 & 941.8 & 70 \\
    \hline
    \multirow{2}{*}{$\mathbf{S_8}$}  & 86.34 & 0.029 & 0.750 & -0.748 & 578.2 & 17 \\
                                     & 74.30 & 0.396 & 2.908 & -2.458 & 809.0 & 70 \\
    \hline\hline
  \end{tabular}   
\end{table*}

\twocolumngrid

\end{appendix}

\bibliography{References}

\end{document}